\documentclass[twocolumn]{aastex701}

\usepackage{booktabs}
\usepackage{amsmath}

 \usepackage{xcolor}
\definecolor{sgrPetersen}{HTML}{785EF0}
\definecolor{sgrBystrom}{HTML}{DC267F}
\definecolor{sgrChandra}{HTML}{FFB000}
\newcommand{\swatch}[1]{\textcolor{#1}{\rule{0.8em}{0.8em}}}

\defcitealias{Petersen2021}{PP21}
\defcitealias{Bystrom2025}{AB25}
\defcitealias{Chandra2025a}{VC25}

\begin{document}

\title{Simulation Based Inference Constraints on the Milky Way--LMC System using Gaia DR4} 

\author[orcid=0000-0001-5550-2057,sname='Brooks']{Richard A. N. Brooks}
\affiliation{Department of Astronomy, Boston University, 725 Commonwealth Ave., Boston, MA 02215, USA}
\email[show]{rabrooks@bu.edu}  

\author[orcid=0000-0002-6993-0826,sname='Cunningham']{Emily C. Cunningham} 
\affiliation{Department of Astronomy, Boston University, 725 Commonwealth Ave., Boston, MA 02215, USA}
\email{ecunnin@bu.edu}

\author[orcid=0000-0002-0572-8012, sname='Chandra']{Vedant Chandra} 
\affiliation{MIT Kavli Institute For Astrophysics and Space Research, 70 Vassar St, Cambridge, MA 02139, USA}
\email{vedant.chandra@cfa.harvard.edu}

\author[orcid=0000-0001-7107-1744, sname='Garavito']{Nicolás Garavito-Camargo} 
\affiliation{
Instituto de Astrofísica, Pontificia Universidad Católica de Chile, Av. Vicuña Mackenna 4860, 782-0436 Macul, Santiago, Chile}
\email{juan.garavito@uc.cl}

\author[orcid=0000-0003-4593-6788, sname='Sanders']{Jason L. Sanders} 
\affiliation{
Department of Physics and Astronomy, University College London, London, WC1E 6BT, UK}
\email{jason.sanders@ucl.ac.uk}

\author[orcid=0000-0003-0807-5261, sname='Dillamore']{Adam M. Dillamore} 
\affiliation{University of Surrey, Stag Hill, Guildford, Surrey, GU2 7XH, UK}
\email{a.dillamore@surrey.ac.uk}

\begin{abstract}
\noindent
The infall of the Large Magellanic Cloud (LMC) into the Milky Way (MW) has displaced the MW's center of mass, manifesting as a \textit{reflex motion} in the velocities of outer halo stars.
Using data from multiple spectroscopic surveys -- H3, SEGUE, MagE, SDSS-V, DESI -- and Gaia DR4, we provide the most precise constraints on the reflex motion to date, as well as constraints on the MW and the LMC masses.
We constrain model parameters using a Simulation Based Inference framework, training on the 3D mean velocities and velocity dispersions of outer halo stars.
With slight sensitivity to the selection and removal of Sagittarius stars, our results agree on the magnitude of the reflex motion as $v_{\rm travel}(r_{\rm gal} =  100 \, \rm kpc) \approx 45\,\rm km \, s^{-1}$ with a typical uncertainty $\lesssim 5 \, \rm km \, s^{-1} $ and exhibiting a growing radial variation. 
We measure the apex direction to point along the past orbit of the LMC at $l_{\rm apex} \approx +10^{\circ}$ and $b_{\rm apex} \approx -80^{\circ}$, exhibiting negligible radial variation.
Our posteriors favor a MW mass slightly lighter than previous studies of $M_{200, \rm MW} \sim  5-6\times 10^{11} \, \rm M_{\odot}$ each with a statistical uncertainty $\sim7.5\%$.
Conversely, our models favor a slightly larger mass for the LMC of $M_{\rm LMC} \sim  20-30\times 10^{10} \, \rm M_{\odot}$ than previous studies, albeit with a larger statistical uncertainty $\sim 20 - 30\%$. 
These results imply that the total mass of the LMC is at least $\sim30\%$ that of the MW.

\end{abstract}


\section{Introduction} 

The Gaia mission, from its launch in 2013 until its end of science observations in 2025, has observed approximately 2 billion stars, mapping the chemical and dynamical properties of our Galaxy in unprecedented detail \citep{Gaia2016, GaiaCollaboration2021, GaiaCollaboration2023, GaiaCollaboration-dr4-contents}. 
So far, data from Gaia up to and including its third Data Release (DR3) has led to a wealth of discoveries in the formation and evolution of our Galaxy \citep[In both chemical and dynamical spaces;][]{Deason2024, Hunt2025}, as well as in its stellar stream population \citep{Bonaca2025}.
On the $2^{\rm nd}$ December 2026, Gaia issued its fourth Data Release \citep[DR4,][]{GaiaCollaboration-dr4-contents}, consisting of $66$ months' worth of observations amounting to $400$ terabytes of data.
This included epoch-level astrometry for the first time.
Moreover, Gaia DR4 includes radial velocity measurements for millions of stars, as well as improving the precision in proper motion velocities by a roughly factor of $\times2-3$. 
In combination with other Galactic spectroscopic surveys, leveraging the exquisite data from Gaia DR4 will further advance our understanding of our Galaxy.

The Milky Way (MW) mass has been estimated through a variety of equilibrium based \citep[e.g.,][]{Zaritsky1989, Deason2012, Gibbons2014, Kupper2015, Williams2015, Williams2017, Malhan2019, Hattori2021, CorreaMagnus2022, Bird2022, Shen2022, Green2023, Dillamore2025b, Medina2025, Medina2026}
and disequilibrium based models \citep[e.g.,][]{Vasiliev2021, Brooks2026c, Silva2026}
with most studies constraining the virial mass of the MW to be $M_{\mathrm{MW}}\sim \,1\times 10^{12}\,\mathrm{M}_{\odot}$ with an uncertainty of approximately $20-30 \%$ \citep[see][for compilations]{Wang2020, Bobylev2023, Hunt2025}.
Disequilibrium models of the Galaxy capture the MW's response to the recent infall of its most massive satellite, the Large Magellanic Cloud (LMC).
In particular, accounting for LMC within Galaxy models is important as neglecting its existence can bias the MW mass by up to $50 \%$ \citep{Erkal2020, Brooks2026c, Silva2026}.

The LMC has just completed its first pericentric passage within the MW \citep{Vasiliev2023, Lucchini2026}, at a distance of $\sim 50 \, \rm kpc$ \citep{Pietrzynski2019} and relative velocity $ > 300 \,\mathrm{km}\,\mathrm{s}^{-1}$ \citep{vanderMarel2002, Kallivayalil2013, Jimenez-Arranz-Gaia-2026}. 
The LMC has a significant mass ratio relative to the MW ($\sim 1:4-10$) with a total mass $M_{\mathrm{LMC}}\sim 10^{11}\,\mathrm{M}_{\odot}$ \citep[e.g.,][]{Besla2007, Besla2010, Boylan-Kolchin2011, Penarrubia2016, Erkal2019, Koposov2023, Kravtsov2024, Benisty2024, Watkins2024, Warren2025, Brooks2026c}.
This recent MW--LMC interaction has caused a state of dynamical disequilibrium observed throughout the entire Galaxy.
Broadly, this can be separated into two main phenomena.
Firstly, the MW--LMC interaction has produced a density and kinematic wake in the MW's dark matter halo \citep{Weinberg1998, Garavito-Camargo2019, Garavito-Camargo2021, Tamfal2021, Rozier2022, Foote2023},
and stellar halo \citep[e.g.,][]{Belokurov2019, Conroy2021, Cavieres2025, Chandra2025a, Yaaqib2024, Bystrom2025, Fushimi24, Amarante2024, Sheng2025}.
Secondly, the MW has experienced a radially differential acceleration towards the LMC \citep[e.g.,][]{Gomez2015, Garavito-Camargo2019, Petersen2020}.
To a Galactocentric observer, the Galactic northern sky appears to be red-shifted and the Galactic southern sky blue-shifted because the halo moves preferentially ‘up’, towards the Galactic north. 
This ‘reflex' displacement is observed in both density \citep{Garavito-Camargo2021, Conroy2021, Amarante2024} and radial velocities \citep{Erkal2019, Cunningham2020, Petersen2021, Erkal2021, Yaaqib2024, Bystrom2025, Chandra2025a}.
The magnitude of the reflex motion is called the \textit{travel velocity} and has been constrained to $\approx 30-40 \rm \, km \,s^{-1}$  in the outer MW halo \citep{Petersen2021, Yaaqib2024, Bystrom2025, Chandra2025a, Brooks2026b, Brooks2026c}. 
Meanwhile, its on-sky orientation is called the \textit{apex} direction of the reflex motion. The preferred apex direction is primarily sensitive to the survey dataset used, and crucially on the adopted selection procedure to identify and remove any stars belonging to the Sagittarius stellar stream \citep[e.g., discussions within][Verwohlt et al., in prep.]{Chandra2025a, Bystrom2025}.
Therefore, methods with the flexibility to readily explore the effect of Sagittarius selections on the resulting inference of MW--LMC model parameters are especially useful. 

Simulation Based Inference\footnote{Also called \textit{likelihood-free inference} or \textit{distribution-free inference}. These names are slightly misleading: rather than being likelihood-free, the inference implicitly estimates the likelihood from many forward simulations instead of defining it explicitly.} \citep[SBI,][]{Cranmer2020}  is a statistical framework for model parameter inference in complex modelling scenarios, often when traditional analytic methods are impractical or impossible.
SBI is particularly well-suited for estimating posterior distributions when the likelihood cannot be written down explicitly or is intractable from simulations e.g., when survey selection effects limit the use of simple likelihood functions.
Instead, many forward simulations are used to generate samples of the data from a set of chosen model parameters and estimate the likelihood space.
Within astrophysics, SBI is being increasingly used and applied throughout a range of different sub-disciplines \citep[e.g.,][]{Weyant2013, Alsing2019, Jeffrey2021, Lemos2021, Hermans2021, vonWietersheim-Kramsta2024, Lovell2024, Widmark2025, Sante2025, XiangyuanMa2025, Jeffrey2025, Saoulis2025, Saoulis2026, Braspenning2026}. 

In previous studies, we have employed SBI to quantify the MW--LMC system \citep{Brooks2026b, Brooks2026c, Brooks2026a}.
This approach is complementary to other studies which directly measure the reflex motion from the data using likelihood-based approaches  \citep[e.g.,][]{Petersen2021, Yaaqib2024, Bystrom2025, Chandra2025a}.
In \citet{Brooks2026a} we presented the SBI framework to infer model parameters of the MW--LMC system using the dynamics of outer halo stars. Further, we demonstrated that an SBI framework trained on many low-fidelity MW--LMC simulations is able to capture the relevant physics of higher fidelity simulation suites \citep[e.g., $N$-body simulations and cosmological analogues,][respectively]{Garavito-Camargo2019, Hopkins2018}.
In \citet{Brooks2026b} we applied this SBI framework to outer halo catalogs from the Dark Energy Spectroscopic Instrument \citep[DESI,][]{Bystrom2025} survey and the H3 + SEGUE + MagE \citep{Chandra2025a} combined survey to constrain the MW--LMC system. However, a limitation of this study was that only the mean velocities of stars were used for the analysis.
To address this, in \citet{Brooks2026c} we expanded the SBI framework to allow both the mean velocities and velocity dispersions of outer halo stars to be used for model parameter inference. 
With this approach, we constrained the MW and LMC masses, as well as the reflex motion. Using the H3 + SEGUE + MagE outer halo catalog, with proper motion data from Gaia DR3, we found that the total LMC infall mass must be \textit{at least} $20\%$ that of the MW's total present-day mass.

The aims of this study are three-fold.
Firstly, we update the proper motions as measured by Gaia from DR3 to DR4. 
For the same spectroscopic survey, comparing the constraints on model parameters in this work derived using Gaia DR4 to previous results using Gaia DR3, will directly show the effect of improved proper motion information across the Gaia data releases. 
Secondly, at the time of inference, we combine data from multiple public spectroscopic outer stellar halo surveys to constrain the MW--LMC system. 
In particular we use radial velocity data from the H3 \citep{Conroy2019}, Sloan Extension for Galactic Understanding and Exploration \citep[SEGUE,][]{Yanny2009},  Magellan Echellette Spectrograph \citep[MagE,][]{Marshall2008}, the $5^{\rm th}$ generation of the Sloan Digital Sky Survey \citep[SDSS-V,][]{Kollmeier2026, SDSS-Collaboration2026, Chandra2026} and the DESI \citep{Cooper2023, Bystrom2025, DESICollaboration2025} outer halo surveys. 
Finally, we demonstrate how the chosen selection and removal of stars belonging to the Sagittarius stream affects the constraints on the MW--LMC system.

The layout of this work is as follows. 
In Sec.~\ref{sec:data}, we describe the data catalogs used throughout this work, defining the summary statistics used for inference. 
In Sec.~\ref{sec:sims}, we describe the MW--LMC simulations used to train the SBI framework. 
In Sec.~\ref{sec:sbi}, we describe choices made for the machine learning architecture used within the SBI framework. 
In Sec.~\ref{sec:results}, we present results on the MW and LMC enclosed and total masses, and the reflex motion.
In Sec.~\ref{sec:discussion}, we discuss these updated results in context, acknowledge model limitations and present avenues for future progress.
In Sec.~\ref{sec:conclusions}, we summarize our findings.

\section{Data}\label{sec:data} 

\subsection{Selection criteria}

In this section, we describe the stellar halo catalogs from each spectroscopic survey considered in this work.
This includes any criteria used to select stars belonging to the MW stellar halo, some of which are common across all surveys.
This includes:

\begin{description}
    \item[Distance range] We select all stars at Heliocentric distances $d_{\rm helio }>30 \, \rm kpc$.
    \item[Distance uncertainty] We select stars with a distance uncertainty less than $25\%$. 
    \item[Removal of known substructures] We remove all high probability members, i.e., greater than $90\%$ membership probability, of known globular clusters \citep{Vasiliev2021b} and stars within $1^{\circ}$ of dwarf galaxies \citep{Pace2022}.  
    \item[Removal of Magellanic Clouds] To ensure the removal of any stars belonging to the Magellanic Clouds, we excise stars in the Galactic segment: $(l \,[^\circ],b \,[^\circ]) \in (\{-95, -60 \} , \{-90, -20 \})$. 
    \item[Removal of the Magellanic Stellar Stream] Where they appear in the datasets considered, we remove any of the 30 stars identified to belong to the Magellanic Stellar Stream \citep[][who identified 13, 5, and 12 stars, respectively]{Chandra2023b, Cavieres2026, Viswanathan2026}.
    \item[Sagittarius stream] We remove stars associated with the Sagittarius stellar stream and remnant. We explore three separate choices for the removal of Sagittarius stars in Sec.~\ref{sec:sgr-cuts}. 
\end{description}

\noindent
Any additional survey specific selection criteria will be discussed within each subsection of Sec.~\ref{sec:spec-surveys}.

\begin{figure}
    \centering
    \includegraphics[width=\linewidth]{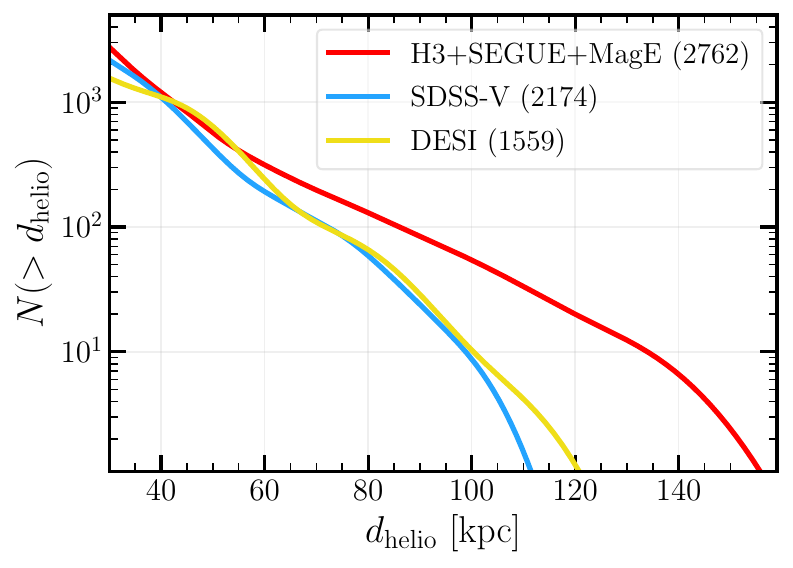}
    \caption{\textbf{Heliocentric distance distribution of outer halo catalogs:} Number of stars beyond a given distance for the H3 + SEGUE + MagE (red), SDSS-V (cyan) and DESI (gold) outer halo catalogs \textit{prior} to excising stars belonging to the Sagittarius stellar stream.}
    \label{fig:1}
\end{figure}

\begin{figure*}
    \centering
    \includegraphics[width=\linewidth]{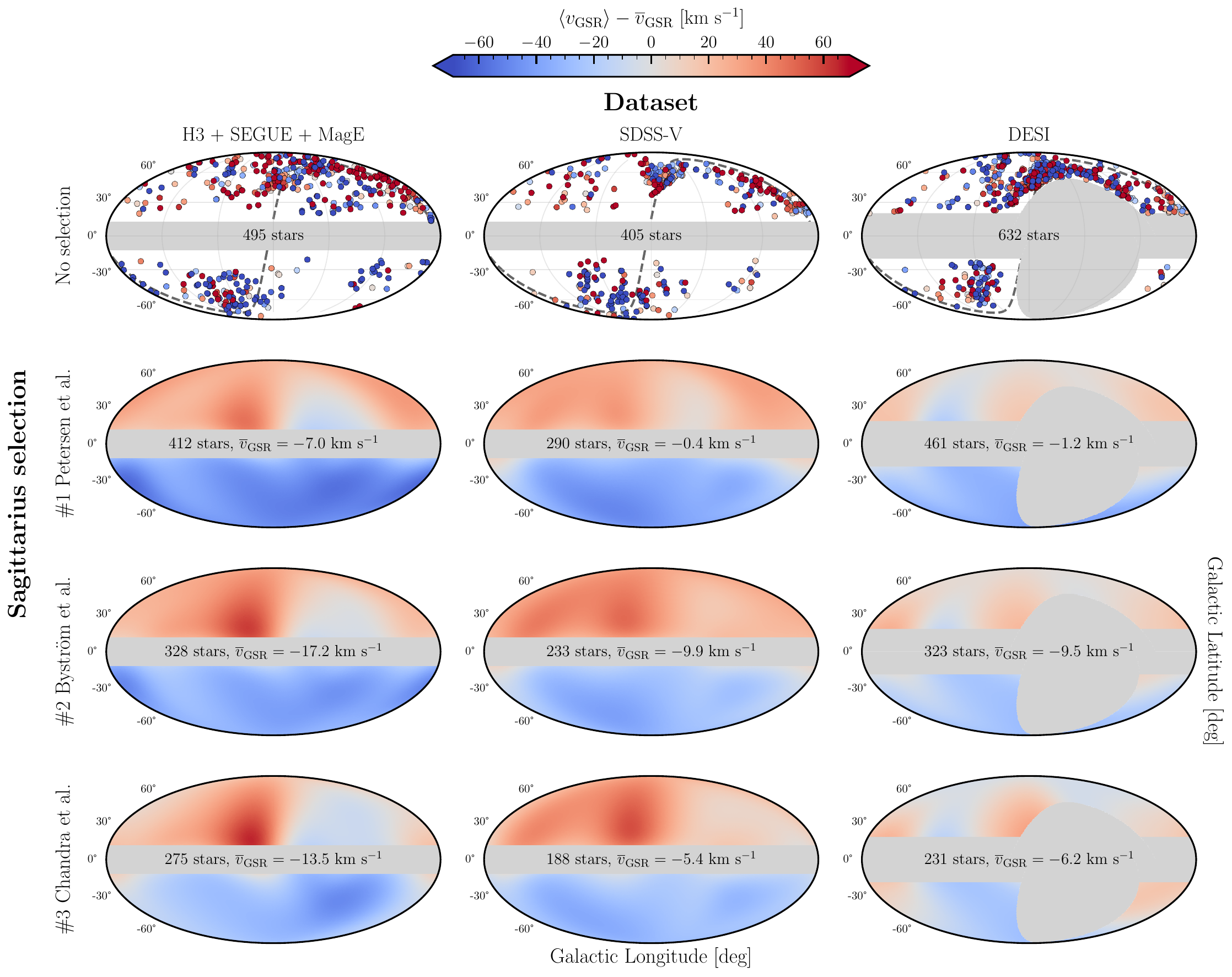}
    \caption{\textbf{All-sky radial velocity distributions:} Top row shows the all-sky radial velocity distributions for outer halo catalogs between $d_{\rm helio} \in [50, 100] \, \rm kpc$ \textit{before} excising Sagittarius stream stars. For reference, we show the orbital plane of the Sagittarius stream as the grey dashed line \citep[computed using the \texttt{SagittariusLaw10} frame as implemented in \texttt{gala};][]{gala}.
    In the rows below, we show the kernel smoothed radial velocity distributions for outer halo stars between $d_{\rm helio} \in [50, 100] \, \rm kpc$ \textit{after} excising Sagittarius stream stars. 
    Columns left to right show the H3 + SEGUE + MagE, SDSS-V and DESI datasets, while the rows top to bottom show the \citet{Petersen2021}, \citet{Bystrom2025} and \citet{Chandra2025a} Sagittarius selections.}
    \label{fig:2}
\end{figure*}

\subsection{Spectroscopic survey datasets} \label{sec:spec-surveys}

 In Table.~\ref{tab:star_counts} we provide an overview of the number of stars retained in each survey catalog after various selection cuts, as well as links to the relevant public databases.  

\begin{table*}
    \centering
    \caption{Number of stars in each spectroscopic survey: all stars beyond $30 \, \rm kpc$, after the non-Sagittarius selections, and after each Sagittarius stream selection. We use the shorthand for the Sagittarius selections for \citet[PP21,][]{Petersen2021}, and \citet[AB25,][]{Bystrom2025}, \citet[VC25,][]{Chandra2025a}. }
    \label{tab:star_counts}
    \begin{tabular}{l r r r r r l}
        \toprule
        & & & \multicolumn{3}{c}{Sagittarius selection} & \\
        \cmidrule(lr){4-6}
        Survey & $N_{\rm stars}(d_{\rm helio}> 30 \, \rm kpc)$ & Non-Sagittarius & $\#1$ & $\#2$ & $\#3$ & Data access \\
        & & selection & \citetalias{Petersen2021} & \citetalias{Bystrom2025} & \citetalias{Chandra2025a} & \\
        \midrule
        H3 (Red Giant Branch)                    & $1,923$ & $1,391$& -- & -- & -- & \href{https://dataverse.harvard.edu/dataset.xhtml?persistentId=doi:10.7910/DVN/N71AZ0}{Public dataset} \\
        SEGUE (Red Giant Branch)                & $1,256$ & $1,208$& -- & -- & -- & \href{https://zenodo.org/records/16105186}{Public dataset} \\
        MagE (Red Giant Branch)                 & $191$& $163$& -- & -- & -- & \href{https://zenodo.org/records/25255898}{Public dataset}\\
        \cmidrule(lr){1-7}
        H3 + SEGUE + MagE     & $3,370$  & $2,762$& $2,075$& $1,573$& $1,422$& -- \\
        \midrule
        SDSS-V (Red Giant Branch)               & $2,311$ & $2,174$& $1,557$& $1,137$& $926$& \href{https://www.sdss.org/dr20/data_access/value-added-catalogs/?vac_id=10022}{Public dataset} \\
        DESI (Blue Horizontal Branch)                 & $1,559$ & $1,559$ & $1,108$ & $861$ & $742$& \href{https://data.desi.lbl.gov/doc/releases/dr1/vac/mws-bhb/}{Public dataset} \\
        \bottomrule
    \end{tabular}
\end{table*}

\subsubsection{H3 + SEGUE + MagE}\label{sec:h3-segue-mage}

The H3 Spectroscopic Survey \citep{Conroy2019} has conducted a spectroscopic survey of MW halo stars with the Hectochelle instrument \citep{Szentgyorgyi2011} on the $6.5\rm m$ MMT telescope at the Whipple Observatory in Arizona. 
The goal of H3 is to complement Gaia astrometry with spectroscopic distances and radial velocities, producing a large sample of MW halo stars with full 6D phase-space information to directly probe the Galaxy's accretion history.
We use the final public H3 sample, comprising observations up to the end of science operations in June 2024, and select stars with reliable stellar parameters from \texttt{MINESweeper} \citep{Cargile2020}.
For all catalogs using \texttt{MINESweeper} derived stellar parameters, we only retain sources with \texttt{FLAG == 0}.
This ensures no sources with known issues, e.g., very low signal-to-noise, are included in the analysis. 
Moreover, we find and eject any remaining spurious fits based on e.g., inconsistent parallaxes compared to Gaia, main sequence turn-off stars incorrectly classified as dwarfs, or unbound orbital energies.

The SEGUE survey \citep[][]{Yanny2009} observed $\sim230,000$ stars with the low-resolution BOSS spectrograph as a part of the Sloan
Digital Sky Survey \citep[SDSS,][]{York2000} to investigate the structure of the MW.
We use the stellar parameters computed from fitting the spectra using the \texttt{MINESweeper} code \citep{cargile_2025_16105186, Chandra2026}.
Both H3 and SEGUE's observations are prodominantly in the northern Galactic hemisphere.

The MagE spectrograph \citep[][]{Marshall2008} on the $6.5\rm m$
Magellan Baade Telescope at Las Campanas Observatory was used to conduct a spectroscopic survey of bright Red Giant Branch (RGB) stars in the outer halo  \citep{Chandra2023b, Chandra2023a, Chandra2025a}. 
Specifically, this tailored survey targeted the most distant $r > 50$~kpc RGB stars in the southern Galactic hemisphere.
The selection procedure for the target sample of RGB stars is described in \citet{Chandra2023a}, and the details of the spectroscopic survey are further described in \citet{Chandra2023b} and \citet{Chandra2025a}. 
Stellar parameters are derived from the spectra using the \texttt{MINESweeper} fitting code \citep{Cargile2020} including parallax measurements from Gaia \citep{GaiaCollaboration2023}.

We combine the H3, SEGUE and MagE outer halo catalogs to create an all-sky dataset, covering the northern and southern Galactic hemispheres, with homogeneously derived stellar parameters and isochrone-based distances computed using the \texttt{MINESweeper} code \citep{Cargile2020}.
When the same star has been observed by multiple surveys, we select a single observation based on the ordering $\rm MagE > H3 > SEGUE$, to maximize radial velocity accuracy.
We choose to make the additional cut to remove stars with unphysical radial or tangential velocities $> 1000\, \rm km \, s^{-1}$.
After applying the selection criteria common across all datasets considered, the final number of stars in the H3 + SEGUE + MagE catalog is $2,762$ before any selection for Sagittarius stars; see Table.~\ref{tab:star_counts}. 
We show the Heliocentric distance distribution of the H3 + SEGUE + MagE sources prior to Sagittarius selections in Fig.~\ref{fig:1} as the red line.

\subsubsection{Sloan Digital Sky Survey -- V}\label{sec:sdss-v}

The ground based all-sky SDSS-V survey \citep{Kollmeier2026} is mapping both Galactic hemispheres in the optical using the Baryon Oscillation Spectroscopic Survey \citep[BOSS,][]{Smee2013} spectrograph.
We use the BOSS--\texttt{MINESweeper} value added catalog from the SDSS-V outer halo survey containing $\sim 100,000$ unique observations within Data Release 20 \citep[DR20,][]{Chandra2026}. 
This catalog derives stellar parameters from BOSS spectra using the \texttt{MINESweeper} fitting routine \citep{Cargile2020}.
Distances are computed using stellar isochrone models within the  \texttt{MINESweeper} pipeline.
After applying the selection criteria common across all datasets considered, the final number of stars in the SDSS-V catalog is $2,174$ before any Sagittarius selections; see Table.~\ref{tab:star_counts}. 
We show the Heliocentric distance distribution of the SDSS-V sources prior to Sagittarius selections in Fig.~\ref{fig:1} as the cyan line.

\subsubsection{Dark Energy Spectroscopic Instrument}\label{sec:desi}

The DESI spectroscopic survey covers around $14,000 \, \rm deg^{2}$, split between the northern and southern Galactic hemispheres, operating on the Mayall 4-meter telescope at Kitt Peak National Observatory, Arizona \citep{DESICollaboration2022}. 
The DESI Milky Way Survey \citep[MWS,][]{Cooper2023} has published data for millions of individual Galactic stars, including a catalog of over $1$ million MW sources with radial velocities and stellar parameters \citep{Koposov2025} released as part of DESI Data Release 1 \citep[DR1,][]{DESICollaboration2025} in March 2025.
We use the public DR1 Blue Horizontal Branch (BHB) star catalog released by the MWS working group, with radial velocities and stellar parameters providing using the \texttt{RVSpecfit} fitting code \citep{Koposov2011, Koposov2019}.

In total, the public DR1 BHB catalog contains $5,441$ unrepeated observations of unique sources.
We use the \texttt{PRIMARY = True} flag to remove duplicate observations and exactly reproduce the BHB catalog used in \citet{Bystrom2025}.
This catalog has already been cleaned to ensure that known substructures, contaminating stars \& unphysical stellar quantities have been removed from the sample \citep[sec.~2.4--2.6 in][]{Bystrom2025}.
The targeting procedure is described in \citet{Cooper2023} with precise distances to each BHB star provided using only their observed colors \citep[equ.~6,][]{Bystrom2025}.
After applying the selection criteria common across all datasets considered, this produces a final catalog of $1,559$ DESI BHB stars before any Sagittarius selections;  see Table.~\ref{tab:star_counts}. 
We show the Heliocentric distance distribution of the DESI sources prior to Sagittarius selections in Fig.~\ref{fig:1} as the gold line.

\subsection{Gaia Data Release 4} 

For the spectroscopic surveys considered in this study, we update the proper motions from Gaia DR3 \citep{GaiaCollaboration2023} to Gaia DR4 \citep{GaiaCollaboration-dr4-contents} measured values.
At a minimum, the extended temporal observational baseline from $33$ to $66$ months between DR3 and DR4 improves the precision in the measured proper motions by a factor of $\sqrt{2}$. 
Further improvement is possible with the continued refinement of Gaia's astrometric global iterative solution, a least-squares algorithm pipeline used to compute the celestial positions, parallaxes, and proper motions from Gaia's observations \citep{GaiaDR4-astrometricsolution}.
For our outer halo catalogs, the average proper motion precision improves by a factor of $\sim$3 from Gaia DR3 to DR4, reflecting both the longer observational baseline and the refined astrometric solution. Unless stated otherwise, we use DR4 proper motions throughout.

\subsection{Sagittarius stream selection}\label{sec:sgr-cuts}

The Sagittarius dwarf spheroidal galaxy merger is often regarded as the most recent, and ongoing, merger event in the MW \citep{Ibata1994}.
The tidally stripped material from Sagittarius orbits the MW, producing a vast stellar stream that wraps around the Galactic halo \citep{Majewski2003, Law2016, Vasiliev2021}.
All spectroscopic surveys considered in this work overlap with the Sagittarius stellar stream.
In this study, we consider 3 different selections for the identification of stars belonging to the Sagittarius stream:

\begin{itemize}
    \item \textbf{Selection 1:} This selection follows the procedure in \citet{Petersen2021} based on the Gaussian mixture model presented in \citet{Penarrubia2021}.  First, we select all stars with latitudes within 20 degrees of the Sagittarius orbital plane \citep{Majewski2003}. Second, we outline a sphere in angular momentum space around the location of the Sagittarius dwarf at $L_{\rm sgr} = (605, -4515, -1267)\rm \, kpc \,km \, s^{-1}$, removing all stars that reside within a $3000 \rm \, kpc \,km \, s^{-1}$ radius.
    \item \textbf{Selection 2:} This selection follows the procedure outlined in \citet[][GitHub repository \href{https://github.com/abystrom/apex-likelihood-fitting/tree/main}{here}]{Bystrom2025}. First, we compute the Sagittarius longitude and latitude coordinates from \citet{Belokurov2014}, removing any catalog stars residing within 15 degrees in latitude of the stream. Second, we remove stars within three line-of-sight depths of the Sagittarius stream’s mean distance track, using the Heliocentric distance and depth profiles along the stream from \citet{Hernitschek2017}. This produced a three-dimensional Sagittarius stream selection, combining the on-sky positions with line-of-sight distances.
    \item \textbf{Selection 3:} This selection follows the procedure outlined in \citet{Chandra2025a}. First, we kinematically remove stars using the angular momentum cuts in \citet{Johnson2020}. This removes stars within 25 degrees in latitude of the stream \citep[as defined in][]{Law2010} and with angular momentum, $L_y < -2.5 - 0.3 \times L_z$ in units of $\rm 10^3 \, kpc \,km \, s^{-1}$. Second, we remove stars within a $10 \, \rm kpc$ distance and with radial velocities within $50 \, \rm km \, s^{-1}$ of the stream at the $3\sigma$ level, given reported uncertainties  \citep[with respect to the best-fit model in][]{Vasiliev2021}.
\end{itemize}

For these 3 different selections of Sagittarius substructure, we excise stars meeting these criteria, producing the final H3 + SEGUE + MagE, SDSS-V and DESI catalogs to use for analysis. 
The number of stars remaining in each outer halo catalog is shown in Table~\ref{tab:star_counts}.
We show a summary of the selections, and the corresponding posterior colors/labels, in Table~\ref{tab:sgr_selections}.
The fewest number of identified Sagittarius stars are removed during selection 1 \citep{Petersen2021}, with the most removed during selection 3 \citep{Chandra2025a}.
These selections could include removing stars which are not associated with the Sagittarius stream; see Fig.~\ref{fig:A1} in Appendix.~\ref{appA}.
These catalogs, `free' of Sagittarius stars, are used to compute the velocity summary statistics used during the model parameter inference.  

\begin{table*}
    \centering
    \caption{Summary of the three Sagittarius stream selections used in this study: PP21 \citep{Petersen2021}, AB25 \citep{Bystrom2025} and VC25 \citep{Chandra2025a}. 
Stars meeting the criteria are removed. 
The final column gives the label and color used for the corresponding posteriors. 
We drop the latitude above the Sagittarius orbital plane, $B_{\rm Sgr}$, from the posterior labels as this cut is common to all selections.}
    \label{tab:sgr_selections}
   \begin{tabular}{l l l}
        \toprule
        Selection & Criteria & Posterior color/label \\
        \midrule
        \#1 \citetalias{Petersen2021} &
        (i) $|B_{\rm Sgr}| < 20^\circ$ \citep{Majewski2003} &
        \swatch{sgrPetersen}~$\vec{L}_{\rm sphere}$ \\
        &
        (ii) $|\boldsymbol{L} - \boldsymbol{L}_{\rm Sgr}| < 3000\,{\rm kpc\,km\,s^{-1}}$ \\
        & with $\boldsymbol{L}_{\rm Sgr} = (605, -4515, -1267)\,{\rm kpc\,km\,s^{-1}}$ &
        \\
        \midrule
        \#2 \citetalias{Bystrom2025} &
        (i) $|B_{\rm Sgr}| < 15^\circ$ \citep{Belokurov2014} &
        \swatch{sgrBystrom}~$D_{\rm Sgr}$ \\
        &
        (ii) $|d - D_{\rm Sgr}| < 3\,\sigma_{D_{\rm Sgr}}$  of \citet{Hernitschek2017} mean stream track &
        \\
        \midrule
        \#3 \citetalias{Chandra2025a} &
        (i) $|B_{\rm Sgr}| < 25^\circ$ \citep{Law2010} \\
        &
        (ii) $L_y < -2.5 - 0.3\,L_z$ \citep[units: $10^3\,{\rm kpc\,km\,s^{-1}}$,][]{Johnson2020} &
        \swatch{sgrChandra}~$L_y$--$L_z$, $D_{\rm Sgr}$ and $V_{\rm los}$ \\
        &
        (iii) $|d - D_{\rm Sgr}| < 10\,{\rm kpc} + 3\sigma_d$ \\
        &
        (iv) $|v_{\rm los} - v_{\rm los,Sgr}| < 50\,{\rm km\,s^{-1}} + 3\sigma_{v}$ &
        \\
        \bottomrule
    \end{tabular}
\end{table*}

\subsection{Velocity summary statistics} 

\begin{figure*}
    \centering
    \includegraphics[width=\linewidth]{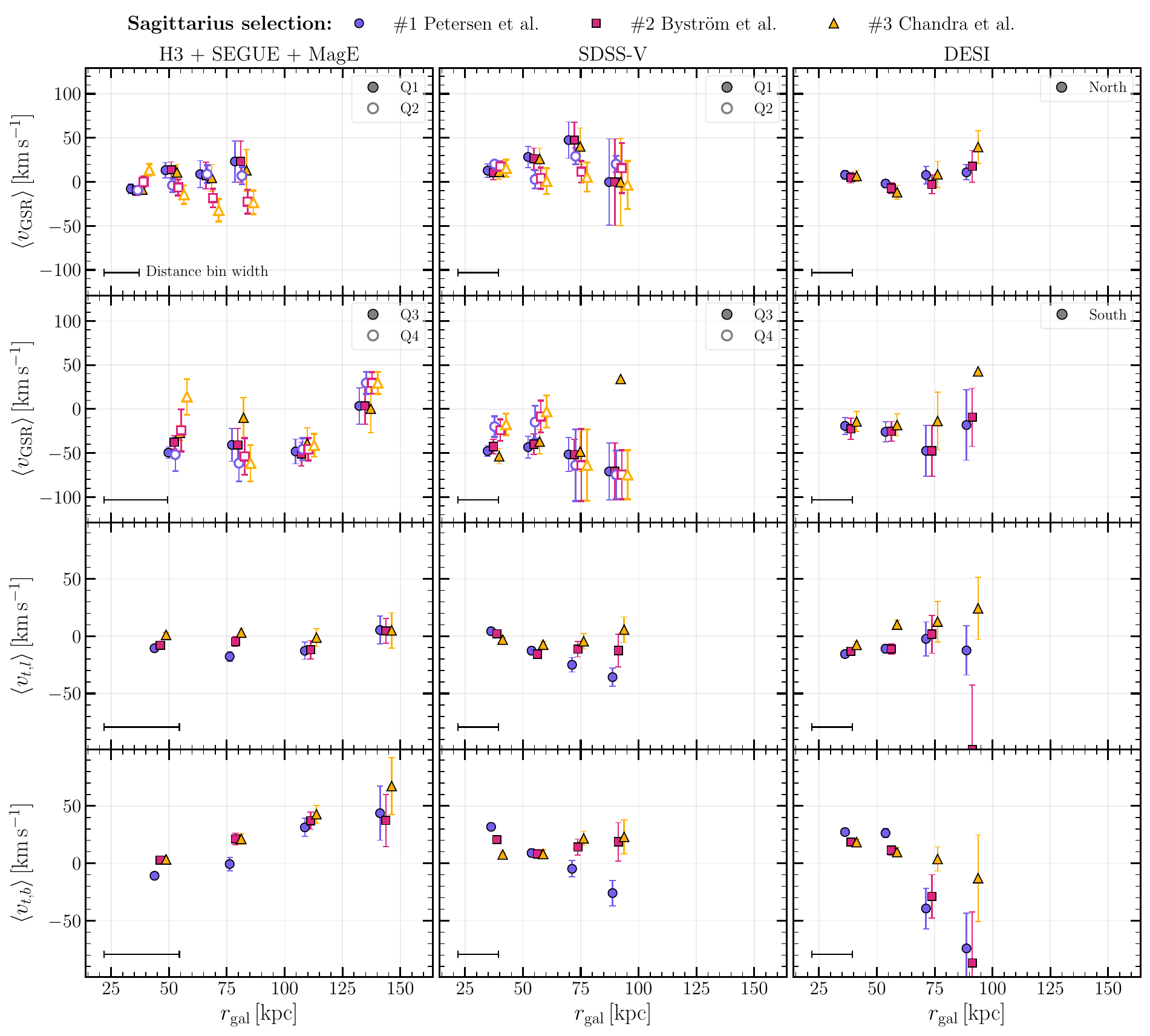}
    \caption{\textbf{Distance-binned mean velocities:} The radial, $\langle{v}_{\rm GSR} \rangle$, and tangential, $\langle v_{\rm t, l} \rangle$ and $\langle v_{\rm t, b} \rangle$, mean velocity summary statistics as a function of Galactocentric distance after the various Sagittarius selections: $\#1$ \citet[][purple circles]{Petersen2021}, $\#2$ \citet[][pink squares]{Bystrom2025} and $\#3$ \citet[][orange triangles]{Chandra2025a}.
    For the H3 + SEGUE + MagE (left column) and SDSS-V (middle column) datasets we show $\langle{v}_{\rm GSR} \rangle$ divided into on-sky quadrants.
    For DESI (right column) we show $\langle{v}_{\rm GSR} \rangle$ divided into its on-sky north/south footprints. 
    Vertical error bars represent the $1\sigma$ uncertainties determined via bootstrap resampling. Distance errors are the bin width. Each Sagittarius selection is slightly separated by $2.5 \, \rm kpc$ for readability. We note, some data points are excluded from the inference; see Sec.~\ref{sec:results} for details. 
    }
    \label{fig:3}
\end{figure*}

\begin{figure*}
    \centering
    \includegraphics[width=\linewidth]{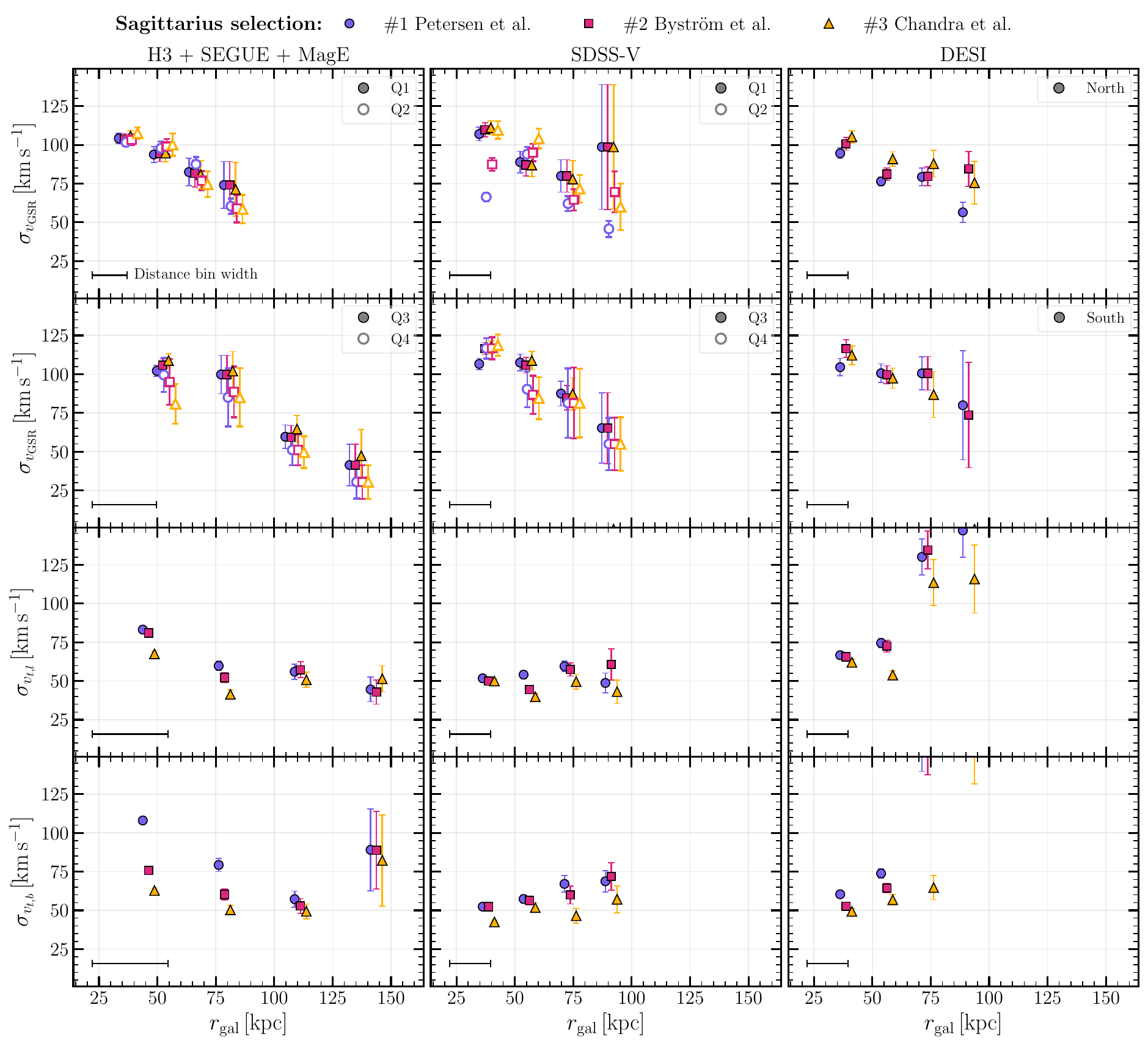}
    \caption{\textbf{Distance-binned velocity dispersions:} The radial, $\langle{\sigma_{v_{\rm GSR}} }\rangle$, and tangential, $\langle \sigma_{v_{\rm t, l}} \rangle$ and $\langle \sigma_{v_{\rm t, b}} \rangle$, velocity dispersion summary statistics as a function of Galactocentric distance after the various Sagittarius selections: $\#1$ \citet[][purple circles]{Petersen2021}, $\#2$ \citet[][pink squares]{Bystrom2025} and $\#3$ \citet[][orange triangles]{Chandra2025a}.
    For the H3 + SEGUE + MagE (left column) and SDSS-V (middle column) datasets we show $\langle{v}_{\rm GSR} \rangle$ divided into on-sky quadrants.
    For DESI (right column) we show $\langle{\sigma_{v_{\rm GSR}} }\rangle$ divided into its on-sky north/south footprints. 
    Vertical error bars represent the $1\sigma$ uncertainties via bootstrap resampling. Distance errors are the bin width. Each Sagittarius selection is slightly separated by $2.5 \, \rm kpc$ for readability. We note, some data points are excluded from the inference; see Sec.~\ref{sec:results} for details. }
    \label{fig:4}
\end{figure*}

This SBI framework to quantify the MW--LMC system uses summary statistics based on the radial and tangential velocity field distributions of outer halo stars. 
In particular, we use the mean velocities and velocity dispersion in a set of distance bins as input data vectors for the SBI pipeline.
The exact choice of distance bins to compute the summary statistics varies slightly between the survey catalogs used in this work, depending primarily on the maximum radial depth and/or on-sky coverage of each given survey.

\subsubsection{Radial velocities}\label{sec:data-measurements-vr}

We compute stellar radial velocities in the \textit{Galactic Standard of Rest} (GSR) frame, $v_{\rm GSR}$, which corrects for the solar motion relative to the Galactic center. For a non-rotating galaxy in equilibrium, the mean radial velocity $\langle v_{\rm GSR} \rangle$ is zero everywhere. However, the infall of the LMC has driven the MW out of equilibrium, producing $\langle v_{\rm GSR} \rangle \neq 0$ throughout the Galaxy.

For the surveys with all-sky coverage, namely H3 + SEGUE + MagE and SDSS-V, we divide the Galactic sky into quadrants and measure the velocity summary statistics as the distance-binned and $3 \sigma$-clipped mean velocities, $\langle{v}_{\rm GSR} \rangle$, and velocity dispersions, $\langle \sigma_{v_{\rm GSR}} \rangle$.
We divide the sky into four quadrants by the signs of Galactic longitude and latitude: Q1 ($l > 0^{\circ}$, $b > 0^{\circ}$), Q2 ($l < 0^{\circ}$, $b > 0^{\circ}$), Q3 ($l > 0^{\circ}$, $b < 0^{\circ}$) and Q4 ($l < 0^{\circ}$, $b < 0^{\circ}$), with $l \in [-180^{\circ}, 180^{\circ}]$.
For DESI, all-sky coverage is not available. Instead, we measure a similar set of mean velocities and velocity dispersions in the DESI northern and southern Galactic footprints. 
In both cases, we choose distance bins wider than the typical distance uncertainties to minimize correlations between adjacent bins.
Using the final outer halo catalogs for each survey, we show the distribution of the radial mean and velocity dispersions as a function of distance in Fig.~\ref{fig:3} \& Fig.~\ref{fig:4} following each Sagittarius selection \citep[$\#1$,][purple circles]{Petersen2021}, \citep[$\#2$,][pink squares]{Bystrom2025} and \citep[$\#3$,][orange triangles]{Chandra2025a}.
Uncertainties are determined via bootstrap resampling. 
For visual clarity, each Sagittarius selection is slightly separated by $2.5 \, \rm kpc$ on the $x$-axis.
Moreover, each panel has a common distance bin error, which is shown once in the corner of each panel.
We note, some data points lie close to or extend beyond the y-limits of Fig.~\ref{fig:3} \& Fig.~\ref{fig:4}. 
Further increasing the y-scale range would make it increasingly difficult to discern between Sagittarius selections for the same data point, hence we refrain from doing so.
Moreover, some data points display no vertical error bar due to only containing a single star. 
These data points are not used during the parameter inference, though we include them here for completeness; see Sec.~\ref{sec:results} for more details.

\subsubsection{Tangential velocities}\label{sec:data-measurements-vt}

The stellar tangential velocities trace the LMC’s perturbation and trajectory throughout its infall into the MW \citep{Erkal2021, Sheng2024, Sheng2025, Chandra2025a}. 
This component of the tangential velocity captures the apparent ‘upward’ reflex motion of outer halo stars as the MW's center of mass is dragged ‘downward’; particularly noticeable in the Galactic latitude direction, $v_{t,b}$.
For all surveys, we calculate all-sky averaged distance-binned, and $3 \sigma$-clipped, mean $\{ \langle{v}_{t,l} \rangle, \langle{v}_{t,b} \rangle \} $ and velocity dispersions $\{ \langle \sigma_{v_{t,l}} \rangle, \langle \sigma_{v_{t,b}} \rangle \}$ for both the longitudinal ($l$) and latitudinal ($b$) components.
Using the final outer halo catalogs for each survey, we show the distribution of the tangential mean and velocity dispersions in Fig.~\ref{fig:3} \& Fig.~\ref{fig:4}. 
These tangential velocities have been corrected for the solar motion and uncertainties determined via bootstrap resampling. 

\section{Simulations} \label{sec:sims} 

We use the same suite of low-fidelity rigid MW--LMC simulations as \citet{Brooks2026c}. Here we summarise the main model components and how we measure the reflex motion from the simulations.
We refer the reader to \citet{Brooks2026c} for full details e.g., Table~1 contains the chosen prior distributions for each model parameter.
In total, we use a set of $32,000$ MW--LMC simulations each with unique parameter values and $20,000$ stellar halo particles.

\subsection{The Milky Way -- LMC potentials}\label{sec:sims-mwlmcpot}

\subsubsection{The Milky Way}\label{sec:sims-MW}

We model the MW dark matter halo with a Navarro-Frenk-White \citep[NFW,][]{Navarro1996, Navarro1997} profile, parametrized by $M_{200}$ and $c_{200}$ (see table~1 in \citet{Brooks2026c} for prior distribution). 
These are defined by a sphere enclosing an overdensity that is 200 times the critical density of the Universe, i.e., $200\rho_{\rm crit}$ where $\rho_{\rm crit} = 3H_{0}^{2}/8\pi G$ and $H_0 = 67.6\,{\rm km\,s^{-1}\,Mpc^{-1}}$ (the default \texttt{astropy} cosmology; \citealt{astropy:2013}). 
The halos are normalized such that the circular velocity at the solar position is $\approx 235\,{\rm km\,s^{-1}}$, consistent with \citet{McMillan2017} within uncertainties.
The stellar components are fixed to the \citet{McMillan2017} values: a spherical bulge of mass $1.2 \times 10^{10}\,{\rm M}_{\odot}$ and an exponential disc of mass $5 \times 10^{10}\,{\rm M}_{\odot}$.

\subsubsection{The LMC}\label{sec:sims-lmc}

We model the LMC dark matter halo as a Hernquist profile parametrized by the total mass, $M_{\rm LMC}$ and scale length, $a_{\rm LMC}$ \citep{Hernquist1990}. 
We normalize the LMC profile to reproduce the observed circular velocity of $(91.7 \pm 18.8)\,{\rm km\,s^{-1}}$ at $8.7\,{\rm kpc}$, corresponding to an enclosed dynamical mass of $M_{\rm LMC}(r < 8.7\,{\rm kpc}) = (1.7 \pm 0.7) \times 10^{10}\,{\rm M}_{\odot}$ \citep{vanderMarel2014}.

\subsubsection{The MW--LMC interaction}\label{sec:sims-mwmlmcint}

We use numerical integration to evolve the trajectories of the MW and LMC under their mutual gravitational attraction \citep[see equ.~3-6 in][]{Brooks2026a}. 
This integration accounts for Chandrasekhar dynamical friction, $\mathbf{a}_{\mathrm{DF}}$, on the trajectory of the LMC \citep{Chandrasekhar1943, Binney2008, Jethwa2016}:

\begin{equation}\label{equ1}
\begin{split}
\mathbf{a}_{\rm DF} &= -\frac{4 \pi G^2 M_{\rm LMC} \, \rho_{\rm MW} \ln \Lambda}{v_{\rm LMC}^3} \\
&\quad \times \left[ \mathrm{erf}(X) - \frac{2X}{\sqrt{\pi}} e^{-X^2} \right] \lambda_{\rm DF} \, \mathbf{v}_{\rm LMC}
\end{split}
\end{equation}

\noindent
where $X = v_{\rm LMC} / \sqrt{2}\sigma_{\rm MW}$ and $\sigma_{\rm MW}$ and $\rho_{\rm MW}$ are the velocity dispersion and total density field of the MW. 
For the dynamical friction, we fix the MW velocity dispersion at $\sigma_{\rm MW} = 120\,{\rm km\,s^{-1}}$, since the result is insensitive to its precise value \citep{Vasiliev2021}. We adopt a Coulomb logarithm of $\ln \Lambda = \ln(100\,{\rm kpc}/\epsilon)$ with softening length $\epsilon = 1.6\,a_{\rm LMC}$, where $a_{\rm LMC}$ is the LMC scale radius \citep[often used when modeling the LMC as a Plummer sphere e.g.,][]{Hashimoto2003, Besla2007, vanderMarel2012, Sohn2013, Kallivayalil2013, Patel2020} and numerator to reflect the approximate mean MW--LMC separation during its infall.
The dimensionless parameter, $\lambda_{\mathrm{DF}}$, modulates the strength of the dynamical friction that the LMC experiences.

\subsection{The Milky Way Stellar Halo}\label{sec:sims-stellarhaloes}

We generate a mock MW stellar halo for each simulation by drawing phase-space samples from radially biased distribution functions in \texttt{agama} \citep{2019MNRAS.482.1525V}, which requires a tracer density profile, a potential and a velocity anisotropy prescription. We use a spheroidal tracer density profile

\begin{equation}
\rho \propto \left( \frac{r}{r_{\rm dens}} \right)^{-1}
\left( 1 + \frac{r}{r_{\rm dens}} \right)^{1 - \gamma}
\end{equation}

\noindent
where $r_{\rm dens}$ is the density profile scale length and the takes the range outer slope $\gamma \in [3, 5]$ to span previous literature values \citep[e.g.,][]{Han2022, Amarante2024, Cavieres2025, Li2025} and  
The fixed inner slope, $\rho \propto r^{-1}$, is formally inconsistent with strongly radially biased distributions via the cusp slope--anisotropy theorem \citep{An2006}, but this is negligible here as we only use stars well beyond the scale radius. 
For the potential, we use the rigid MW model of each simulation; see Sec.~\ref{sec:sims-MW}. We adopt a constant velocity anisotropy, $\beta = \beta_0$, at all radii \citep{Binney2008}.

We sample $20,000$ stars per stellar halo to minimize Poisson noise and ensure that observational uncertainties dominate.
We initialise each equilibrium MW halo to approximately match when the LMC crosses the MW virial radius \citep[$\sim2.2\,{\rm Gyr}$ ago,][]{Garavito-Camargo2019}, and integrate all stars to the present day in the combined MW--LMC potential, including the reflex motion. 
We forward model each stellar halo to replicate each survey (H3 + SEGUE + MagE, SDSS-V and DESI), applying both the survey-specific observational and summary statistic uncertainties to the distance-binned radial and tangential velocity measurements; see Sec.~\ref{sec:data}.
Convolving the simulations with the observational uncertainties is preferred to the reverse problem of deconvolving the observed data by their measurement uncertainties.
The observational velocity summary statistics in Fig.~\ref{fig:3}  \& Fig.~\ref{fig:4}  therefore include measurement uncertainty.
This explains why, for example, $\sigma_{v_{t,l}}$ and $\sigma_{v_{t,b}}$ can appear to \textit{increase} with distance, since tangential velocity errors scale with distance, whereas the intrinsic velocity dispersion is expected to \textit{decrease} \citep{Jeans1915, Binney2008}.
This ensures that the data vectors measured from the simulations are directly comparable to those from the observations.

\subsubsection{The reflex motion}

We measure the reflex motion of the MW in response to the infalling LMC from the present-day distribution of outer halo star particles \citep[as used in][]{Petersen2021, Chandra2025a, Yaaqib2024, Yaaqib2025, Brooks2026b, Brooks2026c, Brooks2026a}.
This method fits an on-sky velocity model which contains nine free parameters. 
We parametrise the dipole reflex motion by its Galactocentric Cartesian velocity, $\vec{v}_{\rm travel} = (v_x, v_y, v_z)$, rather than spherical coordinates, to avoid poor convergence of the maximum likelihood estimation when the apex lies near the Galactic poles. This is transformed to spherical coordinates $(v_r, v_{\phi}, v_{\theta})$ and combined with the mean halo motion, $\vec{v}_{\rm mean} = (\langle v_r \rangle, \langle v_{\phi} \rangle, \langle v_{\theta} \rangle)$, which captures any departure of the bulk halo motion from the travel velocity. The mean Galactocentric halo velocity is then

\begin{equation}
    \langle \vec{v} \rangle = \vec{v}_{\rm travel} + \vec{v}_{\rm mean}
\end{equation}

\noindent
We also fit the intrinsic velocity dispersions $\{\sigma_{v_r}, \sigma_{v_l}, \sigma_{v_b}\}$. 
These are nuisance parameters, used only to estimate the simulation truth for the reflex motion. The measurement uncertainties enter through the SBI velocity summary statistics.
We obtain these estimates by minimizing a Gaussian negative log-likelihood for the line-of-sight velocities and proper motions with \texttt{scipy.optimize}.

We allow the reflex motion model to vary linearly with Galactocentric distance, fitting independent parameter values at $r_{\rm gal} = 40$ and $120\,{\rm kpc}$ and interpolating linearly between them. This gives simulation prior distributions for the reflex motion parameters at any $r_{\rm gal} \in [40, 120]\,{\rm kpc}$, enabling tomographic inference of the reflex motion.

\section{Simulation Based Inference} \label{sec:sbi} 

We adopt the  Density Estimation Likelihood Free Inference (DELFI) approach as implemented in the \texttt{sbi} Python package \citep{tejero-cantero2020sbi} to directly estimate the posterior distribution; often called \textit{neural posterior estimation}.
In this approach, forward simulations are used to learn a conditional density distribution of the data $x_{\text{obs}}$, given the simulation parameters $\theta$, using a density estimation algorithm, e.g., normalising flows, that utilise a series of bijective transformations to convert a simple base distribution e.g., a Gaussian, into the target probability distribution \citep{JimenezRezende2015}. 
DELFI uses all available forward simulations to build the posterior distribution, making it more efficient than simpler approaches like Approximate Bayesian Computation \citep{Alsing2019}. 

Specific choices for the neural network architecture and network training can affect the estimated posterior distributions.
We use \texttt{optuna} \citep{optuna_2019}, an open source hyperparameter optimization framework, to automate the hyperparameter search. 
Optuna minimizes an objective function, chosen to be the negative mean log posterior density of the true parameters i.e., $-\langle \log q(\theta_{\rm true} | x)\rangle$, averaged over the $2000$ held-out tuning simulations. 
This selects the network architecture and learning rate whose trained posterior puts the most probability on the true simulation parameters.
We optimize the following hyperparameters:

\begin{description}
    \item[‘model'] This is the family model used for the invertible transforms in the neural network. Allowed to be either a Masked Autoregressive Flow \cite[MAF,][]{Papamakarios2017, Papamakarios2019} or Neural Spline Flow (NSF).
    \item[‘num\_transforms']  This is how many layers are stacked in the neural network. We search between 3 to 12 layers on a linear scale.
    \item[‘hidden\_features'] This is the width, or number of nodes, to each layer of the neural network.  We search between 32 to 256 on a log scale.
    \item[‘num\_bins'] For NSFs only, this is the number of spline segments per dimension in each NSF transform. We search between 4 to 16 on a linear scale.
    \item[‘learning\_rate']  This is the step size that the neural network uses when updating its weights during training to minimize the loss function. We search between $1\times10^{-5}$ to $2\times10^{-3}$ on a log scale. 
\end{description}

\noindent
We conduct the hyperparameter optimization for each Sagittarius selection, since the selection could in principle change the optimal values, although in practice we find little variation.
Performing the hyperparameter optimization using a reserved set of $2000$ simulations, we find the optimal SBI architecture is an NSF, with 3 layers, 115 hidden features, 4 bins, and a learning rate of $1.8 \times 10^{-3}$ for the Sagittarius selection in \citet{Petersen2021}.
Of the hyperparameters considered, the learning rate has the greatest influence on the resulting posterior, while the model has the least.

\section{Results} \label{sec:results} 

In this section we display the posterior distributions for MW--LMC model parameters conditioned on the radial velocity data from the H3 + SEGUE + MagE, SDSS-V and DESI surveys, and the proper motion velocity data from Gaia DR4, for the three unique Sagittarius selections; see Sec.~\ref{sec:sgr-cuts}.
All figures show posterior contours calculated from $5,000$ posterior samples.
All posterior results are summarized in Table.~\ref{tab:results}.
We validate the posteriors with diagnostic checks, including coverage tests, posterior predictive checks and comparisons of true versus predicted parameters in Appendix \ref{appB}.

\begin{table*}
    \centering
    \renewcommand{\arraystretch}{1.2}
    \caption{Posterior medians and 16th--84th percentile ranges of the model parameters for each Sagittarius selection used in this study: PP21 \citep{Petersen2021}, AB25 \citep{Bystrom2025} and VC25 \citep{Chandra2025a}.
    Posteriors are found using radial velocity data from the H3 + SEGUE + MagE, SDSS-V and DESI spectroscopic surveys, with parallax and proper motion measurements from Gaia DR4. Note, $M_{\rm LMC}/M_{200,\,\rm MW}$ is the ratio of the LMC's infall mass to MW's present-day mass.}
    \label{tab:results}
    \begin{tabular*}{\textwidth}{@{\extracolsep{\fill}} l c c c}
        \toprule
        & \multicolumn{3}{c}{Sagittarius selection} \\
        \cmidrule(lr){2-4}
         & \#1 \citetalias{Petersen2021} & \#2 \citetalias{Bystrom2025} & \#3 \citetalias{Chandra2025a} \\
        Posterior color/label & \swatch{sgrPetersen}~$\vec{L}_{\rm sphere}$ & \swatch{sgrBystrom}~$D_{\rm Sgr}$ & \swatch{sgrChandra}~$L_y$--$L_z$, $D_{\rm Sgr}$ and $V_{\rm los}$ \\
        \midrule
        $M_{200,\,\rm MW}\,[\times 10^{11}\,\rm M_{\odot}]$ & $5.41^{+0.42}_{-0.33}$ & $5.19^{+0.41}_{-0.30}$ & $5.23^{+0.45}_{-0.36}$ \\
        $M_{\rm MW}(<50\,{\rm kpc})\,[\times 10^{11}\,\rm M_{\odot}]$ & $3.34^{+0.13}_{-0.11}$ & $3.27^{+0.13}_{-0.10}$ & $3.28^{+0.14}_{-0.12}$ \\
        $M_{\rm LMC}\,[\times 10^{10}\,\rm M_{\odot}]$ & $24.4^{+8.2}_{-5.4}$ & $26.5^{+7.1}_{-4.4}$ & $22.2^{+8.6}_{-4.7}$ \\
        $M_{\rm LMC}(<50\,{\rm kpc})\,[\times 10^{10}\,\rm M_{\odot}]$ & $10.9^{+2.3}_{-1.9}$ & $11.5^{+2.0}_{-1.8}$ & $10.4^{+2.3}_{-1.7}$ \\
        $M_{\rm LMC}/M_{200,\,\rm MW}$ & $0.45^{+0.17}_{-0.11}$ & $0.51^{+0.15}_{-0.09}$ & $0.42^{+0.18}_{-0.10}$ \\
        \midrule
        $v_{\rm travel}(r_{\rm gal} = 100 \, \rm kpc)\,[\rm km\,s^{-1}]$ & $47.4^{+4.8}_{-4.2}$ & $48.8^{+4.1}_{-3.7}$ & $44.0^{+4.8}_{-4.3}$ \\
        $l_{\rm apex}(r_{\rm gal} = 100 \, \rm kpc)\,[^{\circ}]$ & $16^{+14}_{-23}$ & $15^{+17}_{-27}$ & $11^{+15}_{-18}$ \\
        $b_{\rm apex}(r_{\rm gal} = 100 \, \rm kpc)\,[^{\circ}]$ & $-81.5^{+2.1}_{-2.0}$ & $-79.3^{+2.2}_{-2.1}$ & $-81.7^{+2.2}_{-2.1}$ \\
        \bottomrule
    \end{tabular*}
\end{table*}


\subsection{Inference set-up}

We use the distance binned mean and dispersions of the radial and tangential velocity components from the H3 + SEGUE + MagE, SDSS-V and DESI surveys as input data to train the neural network; see Fig.~\ref{fig:3} and Fig.~\ref{fig:4}.
We remove data points that are poorly represented by the simulations. Such discrepancies may arise because the observations contain unidentified substructure, or because the rigid simulations lack the physics needed to reproduce them. Since SBI requires the simulations to adequately represent the observed data, removing these points is cautionary to avoid model misspecification. 
Specifically, we excise any observed summary statistic lying $\geq 2\sigma$ from the mean of the corresponding simulated statistic. For example, we do not use the outermost $\langle v_{\rm GSR} \rangle$ point in Q4 for the H3 + SEGUE + MagE dataset in all Sagittarius selections for this reason.
We also require a minimum of 5 stars per distance bin for the velocity summary statistics to be computed. 
For example, we exclude the outermost $\langle v_{\rm GSR} \rangle$ point in Q3 for the SDSS-V dataset for all Sagittarius selections. This is most apparent for the \citet{Chandra2025a} selection, where the bin contains a single star and therefore has no error bar.
Excised entries are removed from both the observed and simulated data vectors. Adopting Sagittarius selection \#1 \citep{Petersen2021}, \#2 \citep{Bystrom2025} and \#3 \citep{Chandra2025a} retains $93/128$, $104/128$ and $103/128$ data points, respectively. 
Notably, selection \#1, which removes the fewest Sagittarius stars, retains the fewest data points, possibly indicating contaminating Sagittarius debris remaining in the data, and hence driving discrepancies with the simulations.
Finally, we adopt the present-day Galactocentric position and velocity of the LMC to be $\vec{x}_{\rm LMC} = 
\{-1.2, -41.0,  -27.0\} \, \rm kpc$, $\vec{v}_{\rm LMC} = \{-66.8, -220.3, 210.6 \} \, \rm km \, s^{-1}$ \citep[][computed using Gaia DR4 data]{Jimenez-Arranz-Gaia-2026} 
and the outer slope of the stellar halo to be $\gamma=4.55$  \citep[DESI BHB stars global stellar halo fit,][]{Amarante2024}.

\subsection{Mass of the Milky Way and LMC}

\begin{figure}
    \centering
    \includegraphics[width=\linewidth]{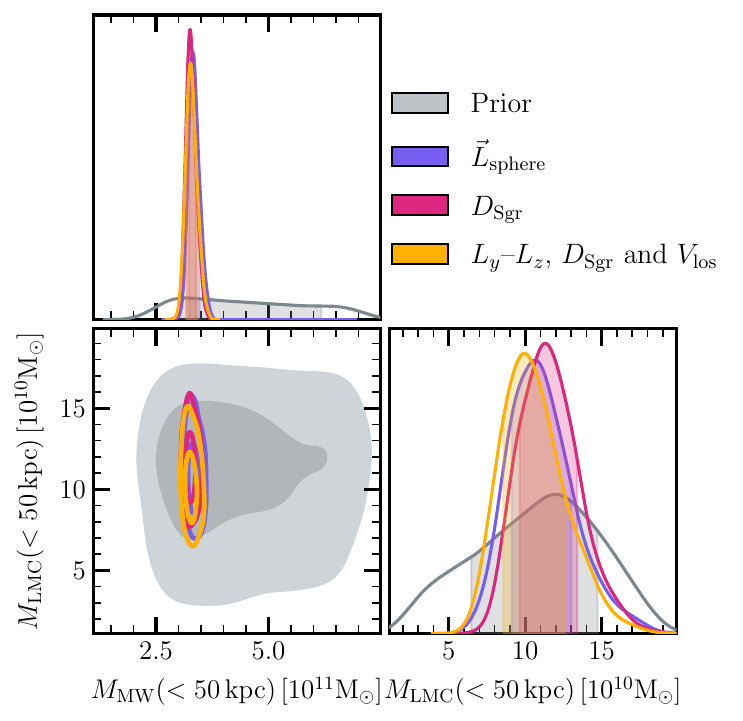}
    \caption{\textbf{The MW and LMC enclosed masses:} The joint, and individual, posterior distributions for the MW and LMC masses enclosed within $50\,\rm kpc$ 
    using data from H3 + SEGUE + MagE, SDSS-V, DESI and Gaia DR4.
    We show the posteriors for the various Sagittarius selections: \citet[][purple]{Petersen2021}, \citet[][pink,]{Bystrom2025} and \citet[][orange]{Chandra2025a} as colored contours, delineating the $1\sigma$ and $2\sigma$ confidence intervals. 
    The prior distributions are shown as the filled grey contours.
    For the 1D posterior panels we show the $16^{\rm th}-84^{\rm th}$ percentiles as shaded regions.}
    \label{fig:5}
\end{figure}

\begin{figure}
    \centering
    \includegraphics[width=\linewidth]{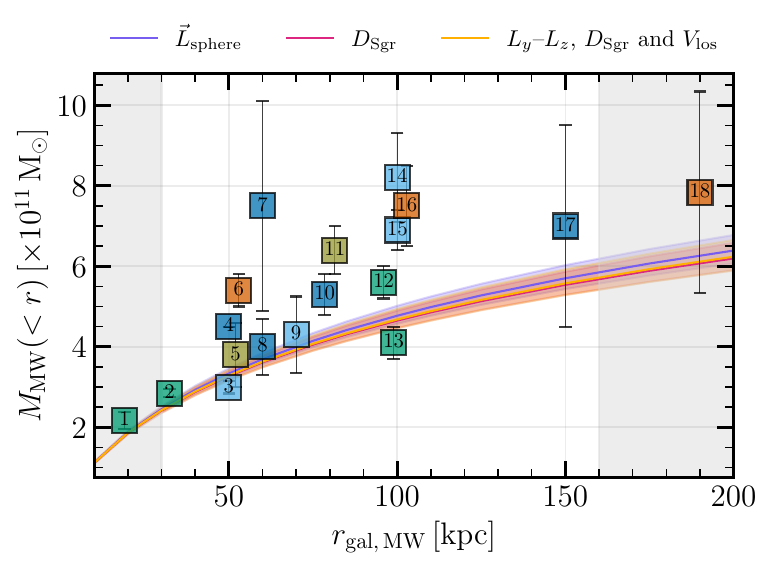}
    \caption{\textbf{Milky Way mass profile:} The MW enclosed mass posteriors for the various Sagittarius selections \citep[purple,][]{Petersen2021}, \citep[pink,][]{Bystrom2025} and \citep[orange,][]{Chandra2025a} as the colored median line and $1\sigma$ shaded region.
    Regions outside of the radial range of the datasets used, $r_{\rm gal} \notin [30 - 160] \, \rm kpc$, are shaded out. 
    A selection of other previous literature values are colored by the observational tracer used; green for stellar streams, dark blue for BHB stars, olive for RRL stars, orange for satellites and globular cluster, and light blue for other stars. 
    The numerical value indicates the referenced study:~
    1 -- \citet{Dillamore2025b},
    2 -- \citet{Koposov2023},
    3 -- \citet{Williams2017},
    4 -- \citet{Williams2015},
    5 -- \citet{Medina2025},
    6 -- \citet{Vasiliev2019},
    7 -- \citet[][quoting the combined MW+LMC enclosed mass]{Silva2026},
    8 -- \citet{Xue2008},
    9 -- \citet{Bird2022},
    10/11 -- \citet{Medina2026},
    12 -- \citet{Vasiliev2021},
    13 -- \citet{Gibbons2014},
    14 -- \citet{McMillan2017},
    15 -- \citet{Shen2022},
    16 -- \citet{CorreaMagnus2022},
    17 -- \citet{Deason2012},
    18 -- \citet{Wang2022}.
    Literature values with the same radial position are slightly separated for readability.}
    \label{fig:6}
\end{figure}

\begin{figure}
    \centering
    \includegraphics[width=\linewidth]{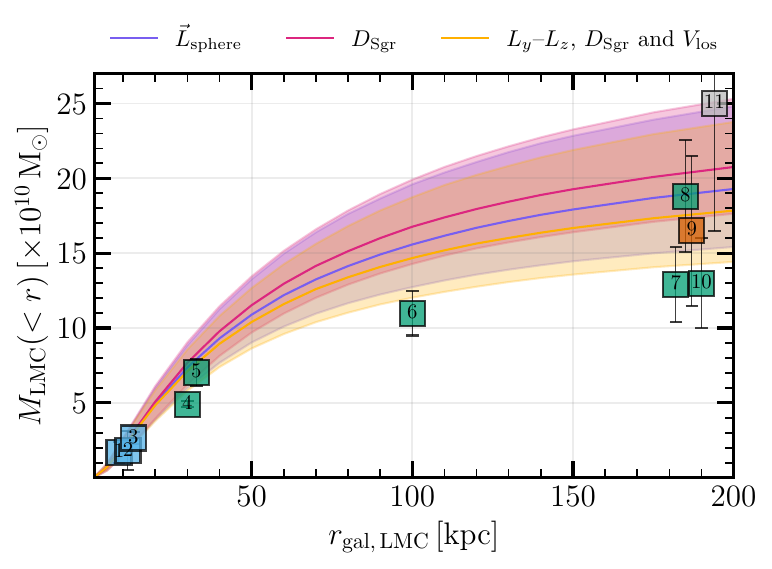}
    \caption{\textbf{LMC mass profile:} The LMC enclosed mass posteriors for the various Sagittarius selections \citep[purple,][]{Petersen2021}, \citep[pink,][]{Bystrom2025} and \citep[orange,][]{Chandra2025a} as the colored median line and $1\sigma$ shaded region.
    A selection of other previous literature values are colored by the observational tracer used; green for stellar streams, grey for Local Group, orange for satellites and sky blue for LMC stars.
    The numerical value indicates the referenced study:~
    1 -- \citet{vanderMarel2014}, 
    2 -- \citet{Cullinane2020}, 
    3 -- \citet{Watkins2024}, 
    4 -- \citet{Warren2025}, 
    5/6/7 -- \citet{Koposov2023}, 
    8 -- \citet{Shipp2021}, 
    9 -- \citet{CorreaMagnus2022}, 
    10 -- \citet{Vasiliev2021}
    and 11 -- \citet{Penarrubia2016}.
    Literature values with the same radial position are slightly separated for readability.}
    \label{fig:7}
\end{figure}

In Fig.~\ref{fig:5} we show the posterior distributions for the MW and LMC masses enclosed within $50\,\rm kpc$ from this study. 
We show the posteriors as colored contours for the various Sagittarius selections \citep[purple,][]{Petersen2021}, \citep[pink,][]{Bystrom2025} and \citep[orange,][]{Chandra2025a} outlining the $1\sigma$ and $2\sigma$ confidence intervals. 
1D posterior panels highlight the $16^{\rm th}-84^{\rm th}$ percentiles as shaded regions.
The prior distributions are shown as the filled grey contours.
Adopting the same color-scheme, we show the enclosed mass profiles of the MW and LMC, relative to their respective centers, in Fig.~\ref{fig:6} \& Fig.~\ref{fig:7}.
Various other enclosed mass measurements are shown as the numbered squares, with the color representing the observational tracer used; see figure caption for details and references.

Using the  \citet[][]{Petersen2021} Sagittarius selection, labeled as $\vec{L}_{\rm sphere}$, we find the enclosed MW and LMC masses within $50 \,\rm kpc$ of their respective centers to be:~$M_{\rm MW}(<50\,\rm kpc) = 3.34^{+0.13}_{-0.11} \times 10^{11} \, \rm M_{\odot}$ 
and $M_{\rm LMC}(<50\,\rm kpc) = 10.9^{+2.3}_{-1.9
} \times 10^{10} \, \rm M_{\odot}$. 
We use our results to constrain the MW mass, $M_{200,\,\rm MW}$, and the total LMC mass, $M_{\rm LMC}$, noting that our data span $r_{\rm gal} \sim 30$--$160\,{\rm kpc}$, so mass estimates beyond this range are extrapolations.
Nevertheless, we find the mass of the MW to be $M_{200,\,\rm MW}\, = 5.41^{+0.42}_{-0.33}  \, \times 10^{11}\,\rm M_{\odot}$ and the total mass of the LMC to be $M_{\rm LMC}\, = 24.4^{+8.2}_{-5.4}  \, \times 10^{10}\,\rm M_{\odot}$ with a corresponding scale radius $a_{\rm LMC} \approx 24.3 \, \rm kpc$.
Given the uncertainties, this implies that the \textit{minimum} mass ratio of the infall LMC mass to present day MW mass is $M_{\rm LMC}/M_{200,\,\rm MW} \gtrsim 34\%$.
We note that the present-day mass ratio will be lower than this, since the LMC has been tidally stripped as it orbits in the MW.

Using the  \citet[][]{Bystrom2025} Sagittarius selection, labeled as $D_{\rm Sgr}$, we find the enclosed MW and LMC masses within $50 \,\rm kpc$ of their respective centers to be:~$M_{\rm MW}(<50\,\rm kpc) = 3.27^{+0.13}_{-0.10} \times 10^{11} \, \rm M_{\odot}$ 
and $M_{\rm LMC}(<50\,\rm kpc) = 11.5^{+2.0}_{-1.8
} \times 10^{10} \, \rm M_{\odot}$. 
Again extrapolating to find total masses, we compute the mass of the MW to be $M_{200,\,\rm MW}\, = 5.19^{+0.41}_{-0.30} \, \times 10^{11}\,\rm M_{\odot}$ and the total mass of the LMC to be $M_{\rm LMC}\, = 26.5^{+7.1}_{-4.4}  \, \times 10^{10}\,\rm M_{\odot}$ with a corresponding scale radius $a_{\rm LMC} \approx 25.7 \, \rm kpc$.
Given the uncertainties, this implies that the \textit{minimum} mass ratio of the infall LMC mass to present day MW mass is $M_{\rm LMC}/M_{200,\,\rm MW} \gtrsim 42\%$.

Using the  \citet[][]{Chandra2025a} Sagittarius selection, labeled as $L_y$--$L_z$, $D_{\rm Sgr}$ and $V_{\rm los}$, we find the enclosed MW and LMC masses within $50 \,\rm kpc$ of their respective centers to be:~$M_{\rm MW}(<50\,\rm kpc) = 3.28^{+0.14}_{-0.12} \times 10^{11} \, \rm M_{\odot}$ 
and $M_{\rm LMC}(<50\,\rm kpc) = 10.4^{+2.3}_{-1.7
} \times 10^{10} \, \rm M_{\odot}$. 
Similarly, we extrapolate to the total masses, finding the mass of the MW to be $M_{200,\,\rm MW}\, = 5.23^{+0.45}_{-0.36} \, \times 10^{11}\,\rm M_{\odot}$ and the total mass of the LMC to be $M_{\rm LMC}\, = 22.2^{+8.6}_{-4.7}  \, \times 10^{10}\,\rm M_{\odot}$ with a corresponding scale radius $a_{\rm LMC} \approx 22.8 \, \rm kpc$.
Given the uncertainties, this implies that the \textit{minimum} mass ratio of the infall LMC mass to present day MW mass is $M_{\rm LMC}/M_{200,\,\rm MW} \gtrsim 32\%$.

To put our results in context, we compare them with literature constraints on the enclosed MW mass derived from a range of techniques and dynamical tracers.
In Fig.~\ref{fig:6} \& Fig.~\ref{fig:7} we show the enclosed mass profiles of the MW and LMC relative to their respective centers. We highlight the posterior median and $1\sigma$ as the solid lines and surrounding shaded area.

For the MW enclosed mass in Fig.~\ref{fig:6}  we show other literature values as the numbered colored squares, with the color reflecting the observational tracer used: stellar streams (green), BHB stars (dark blue), RR Lyrae stars (olive), satellites and globular clusters (orange) and other stars (light blue); see figure caption for references.
For all three Sagittarius selections, our enclosed MW mass profiles agree with most literature values within the uncertainties, with a hint of a slightly lower MW mass across the full radial range.
At $100\,{\rm kpc}$, previously reported values show a large spread, and our posteriors lie within this range, between those of \citet{Gibbons2014} and \citet{Vasiliev2021}.
We note that our results are among the most precise constraints on the MW and LMC masses to date, although they may be overconfident given the restrictive nature of the adopted two-parameter NFW profile.
Overall, the results of this work tend to suggest the mass of the MW to lie in the range $M_{\rm 200, MW} \sim  5-6\times 10^{11} \, \rm M_{\odot}$.

For the LMC enclosed mass in Fig.~\ref{fig:7}  we show other literature values as the numbered colored squares, with the color reflecting the observational tracer used:  stellar streams (green),  Local Group (grey),  satellites (orange) and LMC stars (sky blue); see figure caption for references.
We extend the $x$-axis to $\sim 200 \, \rm kpc $ where we additionally show previous total mass constraints as markers for comparison.
Within uncertainty, for all three Sagittarius selections, our enclosed LMC mass profiles agrees with most literature values, with a hint of a slightly higher LMC mass across the radial range.
Overall, the results of this work tend to suggest the total infall LMC mass to lie in the range $M_{\rm LMC} \sim  20-30\times 10^{10} \, \rm M_{\odot}$.
Combined with the MW mass estimates, our results imply that the LMC is significantly massive relative to the MW, with a possible total infall mass of almost half the MW's mass.

\subsection{The reflex motion}

\begin{figure*}
    \centering
    \includegraphics[width=\linewidth]{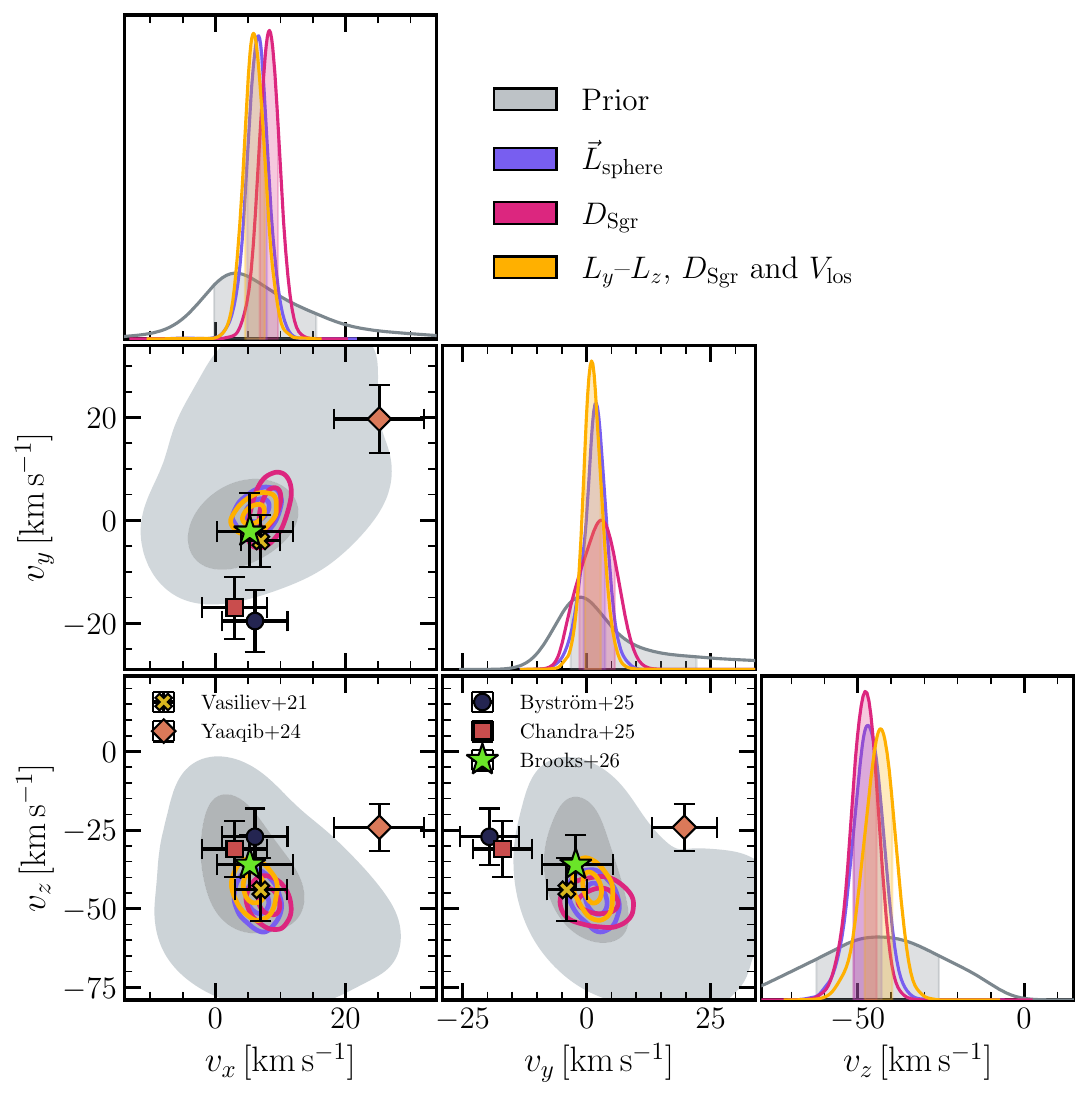}
    \caption{\textbf{The MW reflex motion velocity:} The joint, and individual, posterior distributions of the Galactocentric Cartesian travel velocity components
    using data from H3 + SEGUE + MagE, SDSS-V, DESI and Gaia DR4.
   We show the posteriors for the various Sagittarius selections \citep[purple,][]{Petersen2021}, \citep[pink,][]{Bystrom2025} and \citep[orange,][]{Chandra2025a} as colored contours, delineating the $1\sigma$ and $2\sigma$ confidence intervals. 
    For the 1D posterior panels we show the $16^{\rm th}-84^{\rm th}$ percentiles as shaded regions.
    The measured mean and $1\sigma$ errors from \citet[][yellow cross]{Vasiliev2021}, \citet[][orange diamond]{Yaaqib2024}, \citet[][blue circle]{Bystrom2025} and \citet[][red square]{Chandra2025a} are shown in each panel for comparison.}
    \label{fig:8}
\end{figure*}

This study employs a linear continuity model to capture any radial dependence in the reflex motion parameters; see Sec.~\ref{sec:sims-stellarhaloes}.
Unless otherwise stated, we evaluate and report the reflex motion posteriors at a reference distance of $100\,\rm kpc$.
We describe and show the reflex motion using both the Galactocentric Cartesian $(v_x, v_y, v_z)$ and using the magnitude, $v_{\rm travel}$, and on-sky apex direction $(l_{\rm apex},b_{\rm apex})$.
We provide tabulated values for the magnitude and on-sky apex direction of the reflex motion at this reference distance in Table.~\ref{tab:results}. 

In Fig.~\ref{fig:8} we show the posteriors for the Galactocentric Cartesian velocity components of the reflex motion.
Similarly to before, we show results for the various Sagittarius selections \citet[][purple]{Petersen2021}, \citet[][pink]{Bystrom2025} and \citep[][orange]{Chandra2025a} as colored contours outlining the $1\sigma$ and $2\sigma$ confidence intervals. 
Prior distributions are the grey filled regions.
Each panel also shows previous measurements from \citet[][yellow cross]{Vasiliev2021}, \citet[][SDSS/SEGUE, $r_{\rm gal} > 50\,{\rm kpc}$ bin, orange diamond]{Yaaqib2024}, \citet[][DESI, blue circle]{Bystrom2025}, \citet[][H3 + SEGUE + MagE, best fit at $100\,{\rm kpc}$, red square]{Chandra2025a} and our previous SBI analysis in \citet[][H3 + SEGUE + MagE, evaluated at $100\,{\rm kpc}$, green star]{Brooks2026c}.
In \citet{Yaaqib2024}, \citet{Bystrom2025} and \citet{Chandra2025a}, the reflex motion is fit directly to the observational data as free parameters, independent of any assumed MW--LMC model.
In contrast, \citet{Vasiliev2021}, \citet{Brooks2026c} and the results of this study infer the reflex motion by constraining the models to the data.
Overall, the model based reflex motion estimates tend to agree with one another but disagree with the direct measurements from the data. 
This likely has two causes: the MW--LMC models may share similar systematic biases in their predicted reflex motion, and the direct likelihood-based measurements are sensitive to the complexity of the stellar halo, since each uses a different survey and Sagittarius selection.
We see that the $z$-component of the reflex motion is the most sensitive to the adopted Sagittarius selection, varying by up to $\sim 5 \, \rm km \,s^{-1}$ between selections. On the other hand, there is very little sensitivity in the $x-$ and $y-$components.

\begin{figure*}
    \centering
    \includegraphics[width=\linewidth]{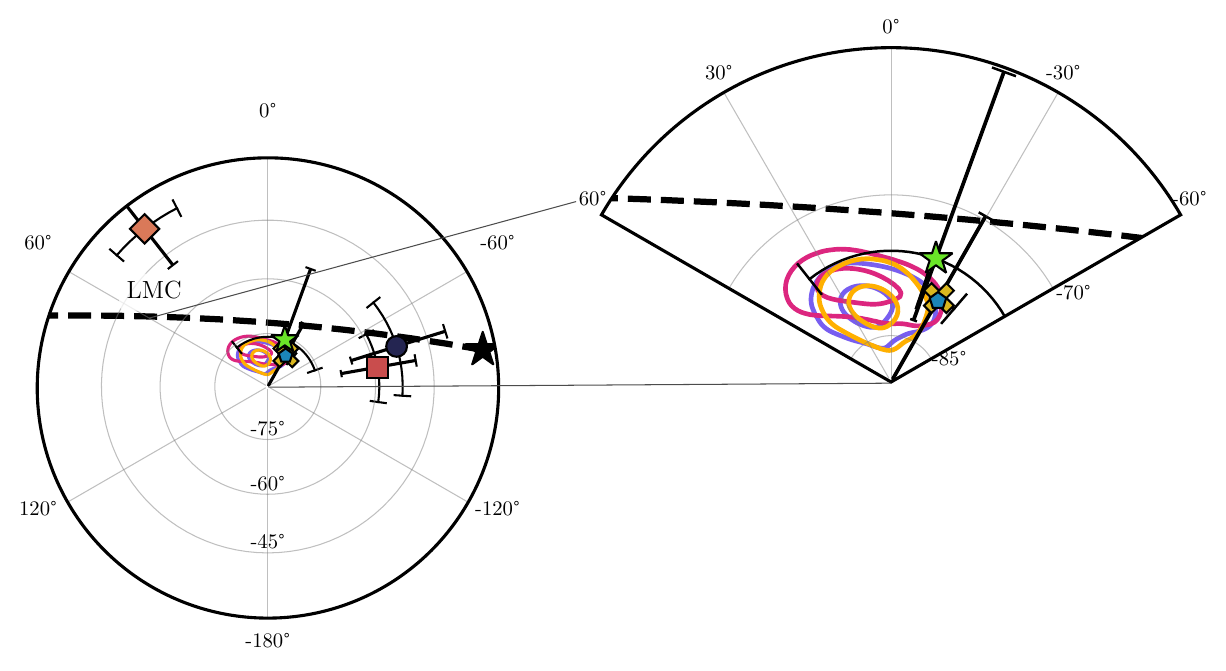}
    \includegraphics[width=\linewidth]{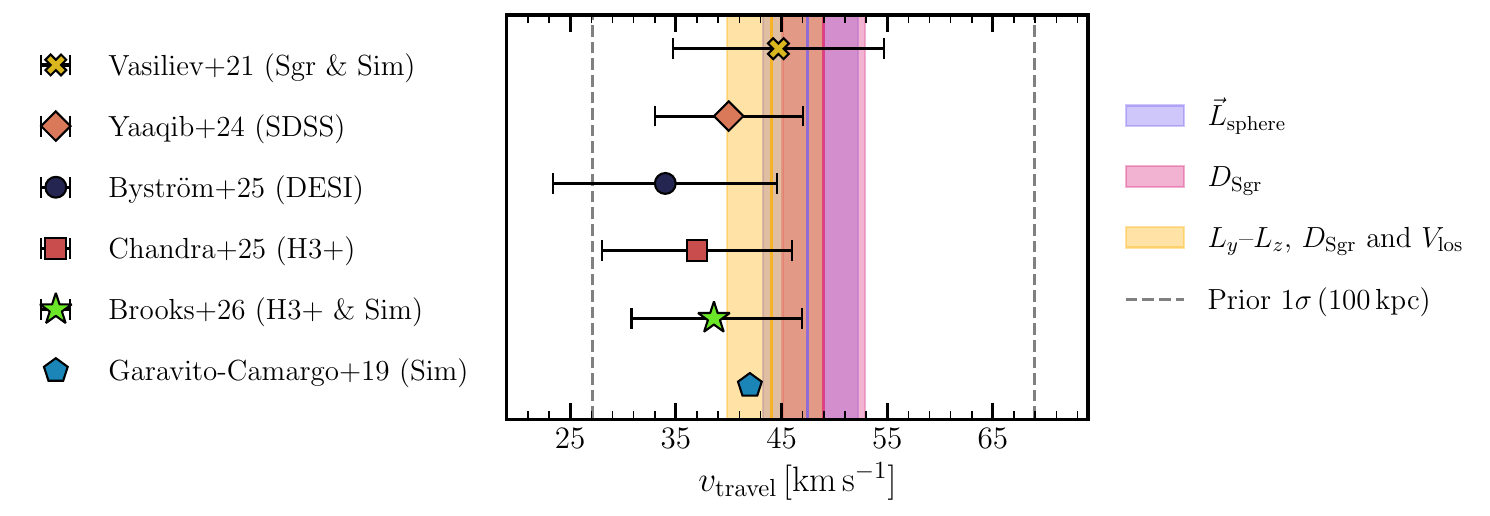}
    \caption{\textbf{Apex direction and magnitude of the reflex motion:} 
    Top panels: Stereographic full and inset projections centered on the south Galactic pole showing the apex direction of the travel velocity, $(l_{\rm apex}, b_{\rm apex})$. 
    The posterior contours are placed at the $40^{\rm th}$ and $87^{\rm th}$ percentiles, corresponding to 2D Gaussian-equivalent levels of $1 \sigma$ and $2\sigma$. 
    Previously measured apex values are shown as markers \citep[][]{Vasiliev2021, Yaaqib2024, Chandra2025a, Bystrom2025, Brooks2026c}. 
    as well as for the fiducial $N$-body simulation in \citet{Garavito-Camargo2019}.
    The past LMC orbit is calculated using the best-fit values from the inference with the present-day location denoted by the black star.
    Lower panel:
    We show the posterior median (line) and $1 \sigma$ percentiles (shaded regions) of the magnitude of the reflex motion, $v_{\rm travel}$, for the various Sagittarius selections \citep[purple,][]{Petersen2021}, \citep[pink,][]{Bystrom2025} and \citep[orange,][]{Chandra2025a}.
    We compare the magnitude of the travel velocity, $v_{\rm travel}$, to the same literature values, showing our posterior medians and $1\sigma$ percentiles as the line and shaded regions.
    Grey dashed lines show the prior $1\sigma$ confidence interval.}
    \label{fig:9}
\end{figure*}

In Fig.~\ref{fig:9} we show the posterior results of the magnitude of the reflex motion $v_{\rm{travel}}$, and its apex direction $(l_{\rm{apex}}$, $b_{\rm{apex}})$ in Galactic coordinates.
The colored contours and markers represent the same information as in Fig.~\ref{fig:8}.
For the previous measurements, we note the dataset used in the figure legend.
Additionally, we show the fiducial MW--LMC $N$-body simulation from \citet[][blue pentagon]{Garavito-Camargo2019}.
We find that for all Sagittarius selections considered, we prefer a longitudinal apex direction $l_{\rm apex} \sim +10^{\circ}$, i.e., pointing further back on the LMC's infall orbit, and a latitudinal apex direction $b_{\rm apex} \sim -80^{\circ}$.
We note that the direction of the reflex motion, particularly $l_{\rm apex}$ which corresponds mainly to $v_y$ in Galactocentric coordinates, remains a challenge within models to explore the full parameter range. 
The most informative data on the longitudinal apex direction is via $\langle v_{t,l} \rangle$ measurements.
Future all-sky datasets with larger samples will allow velocity summary statistics to be measured independently in each hemisphere or quadrant, helping to better constrain $l_{\rm apex}$.
Additionally, we find that the reflex motion amplitude is consistent with previous constraints but favoring slightly larger values, with $v_{\rm travel}(r_{\rm gal} = 100\,{\rm kpc}) \approx 44-49\,{\rm km\,s^{-1}}$, and uncertainties roughly twice as precise as previous estimates.

\begin{figure}
    \centering
    \includegraphics[width=\linewidth]{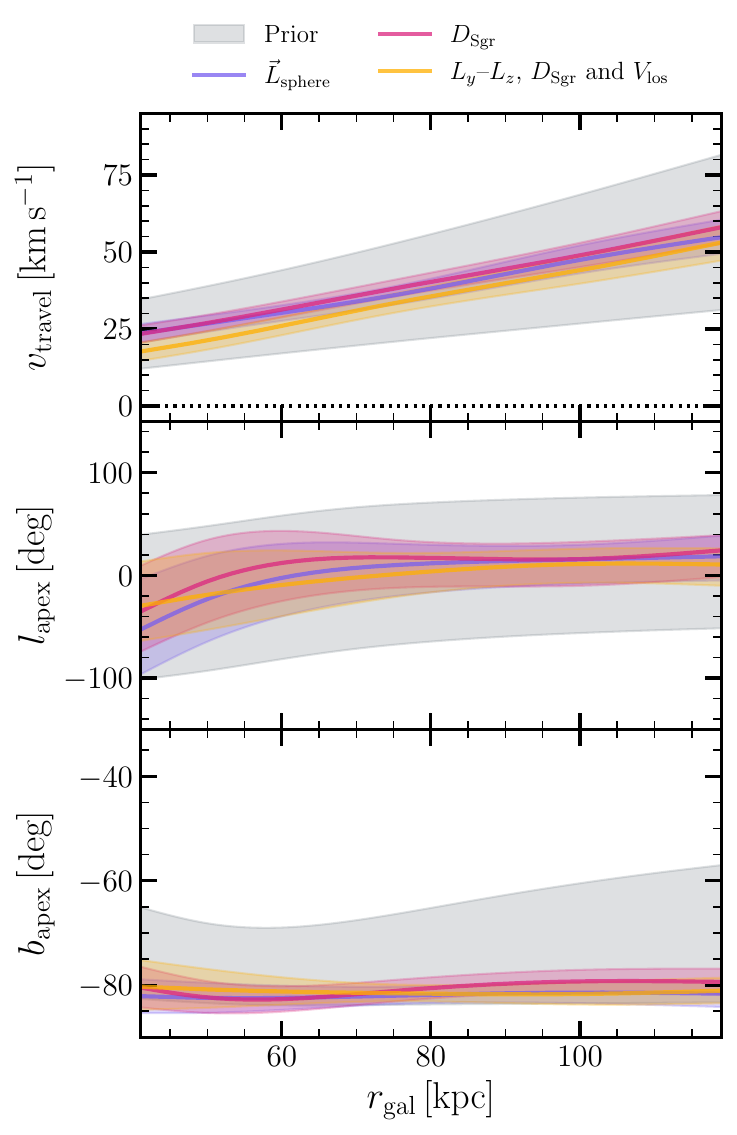}
    \caption{\textbf{Radial variation of the reflex motion:} The radial variation of the magnitude, $v_{\rm travel}$, and the apex direction, $(l_{\rm apex}, b_{\rm apex})$, of the reflex motion posteriors for the various Sagittarius selections: \citet[][purple]{Petersen2021}, \citet[][pink]{Bystrom2025} and \citet[][orange]{Chandra2025a}.
    We show the posterior medians and the $1\sigma$ confidence intervals as the shaded bands.
    The $1\sigma$ simulation prior is shown as the grey region.}
    \label{fig:10}
\end{figure}

In Fig.~\ref{fig:10} we show the radial variation of the reflex motion; see Sec.~\ref{sec:sims-stellarhaloes}.
We show the posterior results for the various Sagittarius selections \citep[purple,][]{Petersen2021}, \citep[pink,][]{Bystrom2025} and \citep[orange,][]{Chandra2025a} as colored median and shaded regions outlining the $1\sigma$ confidence interval. 
We find that $v_{\rm travel}$ grows in amplitude as a function of Galactocentric distance \citep[consistent with fitting the data directly,][]{Chandra2025a}, whereas $l_{\rm apex}$ and $b_{\rm apex}$ exhibit a negligible change \citep[seen both in $N$-body MW--LMC simulations and freely fitting the data,][respectively]{Garavito-Camargo2019, Chandra2025a}.

\section{Discussion} \label{sec:discussion}

\subsection{Model limitations}

Naturally, there are various limitations of this methodology, primarily due to the use of low-fidelity, rigid MW--LMC models when training the SBI framework.
The main limitation of this work is that our low-fidelity MW--LMC simulations cannot well reproduce some of the observed data points.
In particular to avoid model misspecification, we did not use observed summary statistic data points which reside $\geq 2\sigma$ from the mean of the corresponding simulated statistic; see Sec.~\ref{sec:results}. 
Although unresolved substructure in the data may drive some of these discrepancies, discarding data is undesirable in principle, since the data should inform discovery rather than be used only where our models already succeed.
Moreover, any data points which are discrepant with the simulated equivalents may be signaling that important physics is missing from our models.
In \citet{Brooks2026a}, we showed that when the reflex motion is used as the data, a similar SBI framework trained on many low-fidelity MW--LMC simulations recovers the true MW and LMC masses of higher-fidelity simulations, indicating that the low-fidelity models capture most of the relevant physics of the more complex simulation suites.
Nevertheless, effects such as the deformations to the MW and LMC dark matter, and hence stellar haloes are not captured by rigid MW--LMC models \citep[which are captured in $N$-body MW--LMC simulations  e.g., ][]{Garavito-Camargo2019, Garavito-Camargo2021, Lilleengen2023, Sheng2025}.
Multi-fidelity simulation-based inference \citep[MF-SBI,][]{Hikida2025, Saoulis2025, Saoulis2026} offers a way to train a neural posterior estimator on simulation suites of different fidelities. 
Using MF-SBI in future studies to combine the large set of low-fidelity MW--LMC simulations used here with the $\sim$$10^3$ $N$-body simulations of \citet{Sheng2025} will allow the network to learn more complex physics, so that the simulations can reproduce more of the observed data points.
Moreover, alternative, more optimal, summary statistics may exist to extract more information from the velocities of outer halo stars \citep{Sheng2026}. 
Future work will adopt an MF-SBI architecture in which the network learns optimal summary statistics directly from the data.

Finally, the low-fidelity MW--LMC simulations could also be further generalized, for example by  including disequilibrium in the stellar halo prior to the LMC's infall \citep[e.g.,][]{Deason2017}, generalizing the MW dark matter halo to allow for flattening and adiabatic contraction, and by adding simple time dependence to the MW and LMC potentials (e.g., through mass growth or loss). 
Indeed, we highlight this final point because the LMC-to-MW mass ratios quoted here are inferred assuming time-independent MW and LMC potentials, hence differing from the present-day LMC-to-MW mass ratios.

\subsection{Future datasets for the MW--LMC interaction}

One goal of this work was to update the proper motions of our outer halo stars from Gaia DR3 to DR4. The average proper motion precision improves by a factor of $\sim$3 between the two releases, reflecting the longer observational baseline and refined astrometric solution. 
Hence, it is interesting to assess whether this improvement alone alters the inference precision of model parameters.
We show in Appendix~\ref{appC} that updating the proper motions from DR3 to DR4 measured values produces no significant change in parameter precision.
We attribute this to the current set of velocity summary statistic uncertainties as still being dominated by the intrinsic halo velocity dispersion and the number of stars per bin.
The uncertainties in the individual proper motion measurements only matter at much larger distances where there are very few observed halo stars e.g., only $10$s of stars have been observed at distances $\gtrsim 100 \,\rm kpc$; see Fig.~\ref{fig:1}. 
The most informative datasets for constraining the MW, the LMC and the reflex motion will therefore combine precise proper motions with large all-sky catalogs of outer halo stars reaching the most distant parts of the Galaxy.
For example, combining the final SDSS-V \citep{Kollmeier2026} data release, or the future Spec-S5 spectroscopic survey data \citep{Besuner2025}, with Gaia astrometry \citep{GaiaCollaboration-dr4-contents}.
On the other hand, all-sky datasets with preferentially more stars in the inner parts of the Galaxy e.g., pure Gaia halo samples, remain useful for mapping detailed radial and angular perturbations to stellar velocities.
Of note, future datasets will also better constrain the apex direction of the reflex motion, since the velocity summary statistics in each component, particularly the mean velocities $\langle v_r \rangle, \langle  v_{t,l} \rangle$ and $\langle  v_{t,b} \rangle$ can be measured more precisely and/or in finer on-sky regions e.g., the East/West Galactic hemisphere split of $\langle  v_{t,l} \rangle$ is sensitive to the longitudinal apex direction, $l_{\rm apex}$. 

\section{Conclusions} \label{sec:conclusions} 

In this study, we have used an SBI framework \citep[as introduced in][]{Brooks2026b, Brooks2026c, Brooks2026a} to constrain the MW--LMC system from the perturbed kinematics of outer halo stars. 
Unique from previous studies, we have jointly inferred model parameters using radial velocity measurements of stars from multiple spectroscopic surveys (namely the H3, SEGUE, MagE, SDSS-V and DESI surveys)
in combination with Gaia DR4 proper motion measurements, while systematically varying the selection of Sagittarius stream stars.
We consider three unique Sagittarius selections based on \citet[][]{Petersen2021} using an angular momentum based selection, \citet{Bystrom2025} using a distance based selection, and \citet{Chandra2025a} using a combined angular momentum, distance and line of sight velocity based selection. All Sagittarius selections additionally consist of a latitudinal selection around the Sagittarius orbital plane of varying width \citep{Majewski2003}.
Table.~\ref{tab:results} summarizes the constraints on the MW mass, LMC mass and reflex motion at a Galactocentric reference distance of $100 \, \rm kpc$ for each Sagittarius selection. 
We find improved precision in all model parameters compared to previous results obtained with the same technique using a single spectroscopic survey and Gaia DR3 astrometry \citep[e.g., H3 + SEGUE + MagE and Gaia DR3 in][]{Brooks2026c}.
We summarize our main conclusions as follows:
\begin{enumerate}
    \item \textbf{Mass of the Milky Way --} Across all Sagittarius selections, we find the present-day MW mass to be consistent and span the range $M_{\rm 200, MW} \sim  5-6\times 10^{11} \, \rm M_{\odot}$ with a statistical uncertainty $\sim7.5\%$; see Fig.~\ref{fig:5} \& Fig.~\ref{fig:6}.
    \item \textbf{Mass of the LMC --} For all Sagittarius selections, we find the total infall LMC mass to be consistent and lie in the range: $M_{\rm LMC} \sim  20-30\times 10^{10} \, \rm M_{\odot}$ with a typical uncertainty of $\sim20 -30\%$; see Fig.~\ref{fig:5} \& Fig.~\ref{fig:7}.
    \item \textbf{Reflex motion --} Consistent across Sagittarius selections and at a reference distance of $100 \, \rm kpc$, we find the magnitude of the reflex motion to be $v_{\rm travel} \approx  45\,{\rm km\,s^{-1}}$, with a statistical uncertainty $< 5 \,{\rm km\,s^{-1}}$, and the longitudinal and latitudinal apex direction of $l_{\rm apex} \approx +10^{\circ}$ and $b_{\rm apex} \approx -80^{\circ}$, respectively; see Fig.~\ref{fig:8} \& Fig.~\ref{fig:9}.
    \item \textbf{Radial variation of the reflex motion --} In agreement with $N$-body MW--LMC simulations \citep{Garavito-Camargo2019} and methods which directly fit the data \citep{Chandra2025a}, we find that $v_{\rm travel}$ grows in amplitude as a function of Galactocentric distance, whereas $l_{\rm apex}$ and $b_{\rm apex}$ exhibit a negligible change; see Fig.~\ref{fig:10}.
    \item \textbf{Impact of Sagittarius selection --} Overall, the inferred model parameters are only weakly sensitive to the choice of Sagittarius selection. We see subtle changes, up to $\sim 5 \, \rm km \,s^{-1}$ in the $v_z$ component of the reflex motion, depending on the Sagittarius selections.
\end{enumerate}

Our results for the reflex motion and the MW and LMC masses are the most precise to date. 
Nevertheless, combining more realistic simulations (e.g., through MF-SBI) with all-sky datasets containing more distant outer halo stars and precise Gaia proper motions will ultimately allow further refined measurements of reflex motion, while simultaneously constraining the MW and LMC masses.

\begin{acknowledgments}

RANB acknowledges and takes responsibility for the assistance of AI tools (Claude, Anthropic) to help produce the analysis code for this study. No AI generated text appears in the manuscript.

\end{acknowledgments}


\facilities{MMT (Hectochelle), Sloan, Magellan:Baade (MagE), Du Pont, Mayall (DESI), Gaia}

\software{\texttt{sbi} \citep{tejero-cantero2020sbi}, \texttt{agama} \citep{2019MNRAS.482.1525V}, \texttt{gala} \citep{gala}, NumPy \citep{harris2020array}, Matplotlib \citep{Hunter:2007}, Seaborn \citep{Waskom2021}, Astropy \citep{astropy:2013, astropy:2018, astropy:2022}, SciPy \citep{2020SciPy-NMeth}, \texttt{optuna} \citep{optuna_2019}. }

\appendix

\section{Sagittarius selections}\label{appA}

\begin{figure*}
    \centering
    \includegraphics[width=\linewidth]{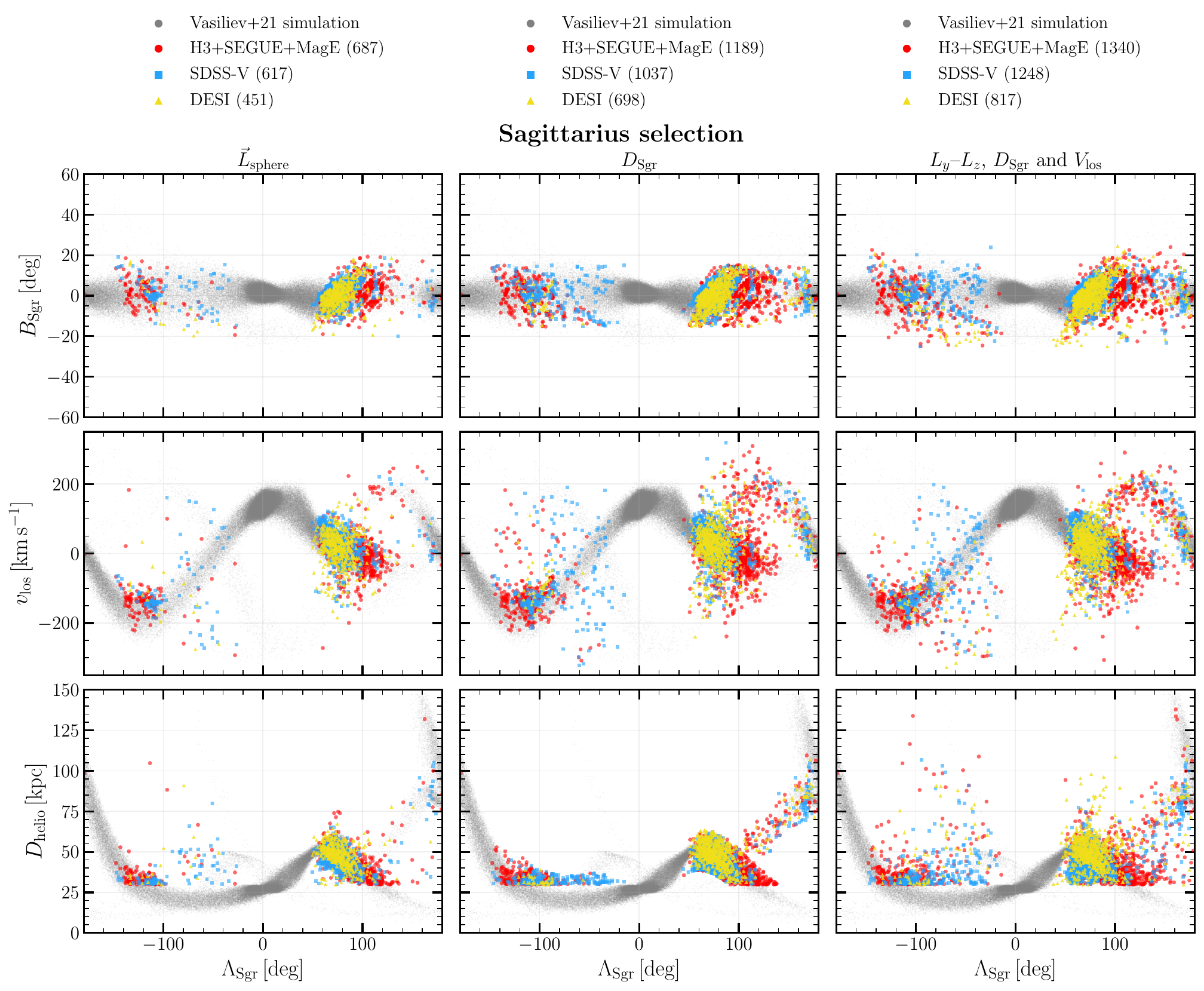}
    \caption{\textbf{Sagittarius selected material:} For each outer halo dataset considered, H3 + SEGUE + MagE (red circles), SDSS-V (blue squares) and DESI (yellow triangles), we compare the Sagittarius selected stars using each selection criteria in \citet[][$\vec{L}_{\rm sphere}$]{Petersen2021}, \citet[][$D_{\rm Sgr}$]{Bystrom2025} and \citet[][$L_y$--$L_z$, $D_{\rm Sgr}$ and $V_{\rm los}$]{Chandra2025a} to the best-fit Sagittarius stream track from \citet[][grey points]{Vasiliev2021}. All stars at distances $d_{\rm helio} < 30 \,\rm kpc$ are excluded; see Sec.~\ref{sec:data}.
    }
    \label{fig:A1}
\end{figure*}

Fig.~\ref{fig:A1} shows the stars identified as Sagittarius members in each outer halo dataset: H3 + SEGUE + MagE (red points), SDSS-V (blue squares) and DESI (yellow triangles). Rows show, from top to bottom, the stream latitude $B_{\rm Sgr}$, line-of-sight velocity and Heliocentric distance as a function of stream longitude $\Lambda_{\rm Sgr}$, computed in the Sagittarius coordinate frame of \citet{Vasiliev2021} using \texttt{gala} \citep{gala}. Columns show the three selections: \citet{Petersen2021}  labeled $\vec{L}_{\rm sphere}$, \citet{Bystrom2025} labeled $D_{\rm Sgr}$ and \citet{Chandra2025a} labeled $L_y$--$L_z$, $D_{\rm Sgr}$ and $V_{\rm los}$. 
We expect the \citet{Chandra2025a} selection to be the most complete, though not the purest, since it also removes some genuine MW halo stars. Consistent with this, this selection flags the most stars in Fig.~\ref{fig:A1}.
Conversely, the \citet{Petersen2021} selection is the purest, but not the most complete, allowing Sagittarius stars to possibly remain in the data. 
Consistent with this, this selection identifies the fewest stars in Fig.~\ref{fig:A1}.

\section{Posterior diagnostic checks}\label{appB}

\subsection{Predictive Posterior Check}

As a diagnostic test, we perform a posterior predictive check (PPC). 
If the simulator adequately describes the observations and the inference has been correctly implemented, data ($x_{\rm post}$) generated using posterior model parameter samples ($\theta_{\rm post}$) should resemble the observed data \citep[$x_{\rm obs}$,][]{Lueckmann21a}.
A PPC therefore provides insight into potential biases, for example by revealing whether the simulated data differ systematically from the observations on which the posterior is conditioned. 
Such discrepancies can indicate model misspecification as well as problems with the inference itself.

We carry out a PPC for each posterior in this study; see Sec.~\ref{sec:results}. 
To do this, we draw parameter values from the posterior, perform the rigid MW--LMC simulations adopting these model parameter values, and then compare the resulting means and dispersions of the radial and tangential velocities with the observed data used to condition the posterior.

\begin{figure*}
    \centering
    \includegraphics[width=\linewidth]{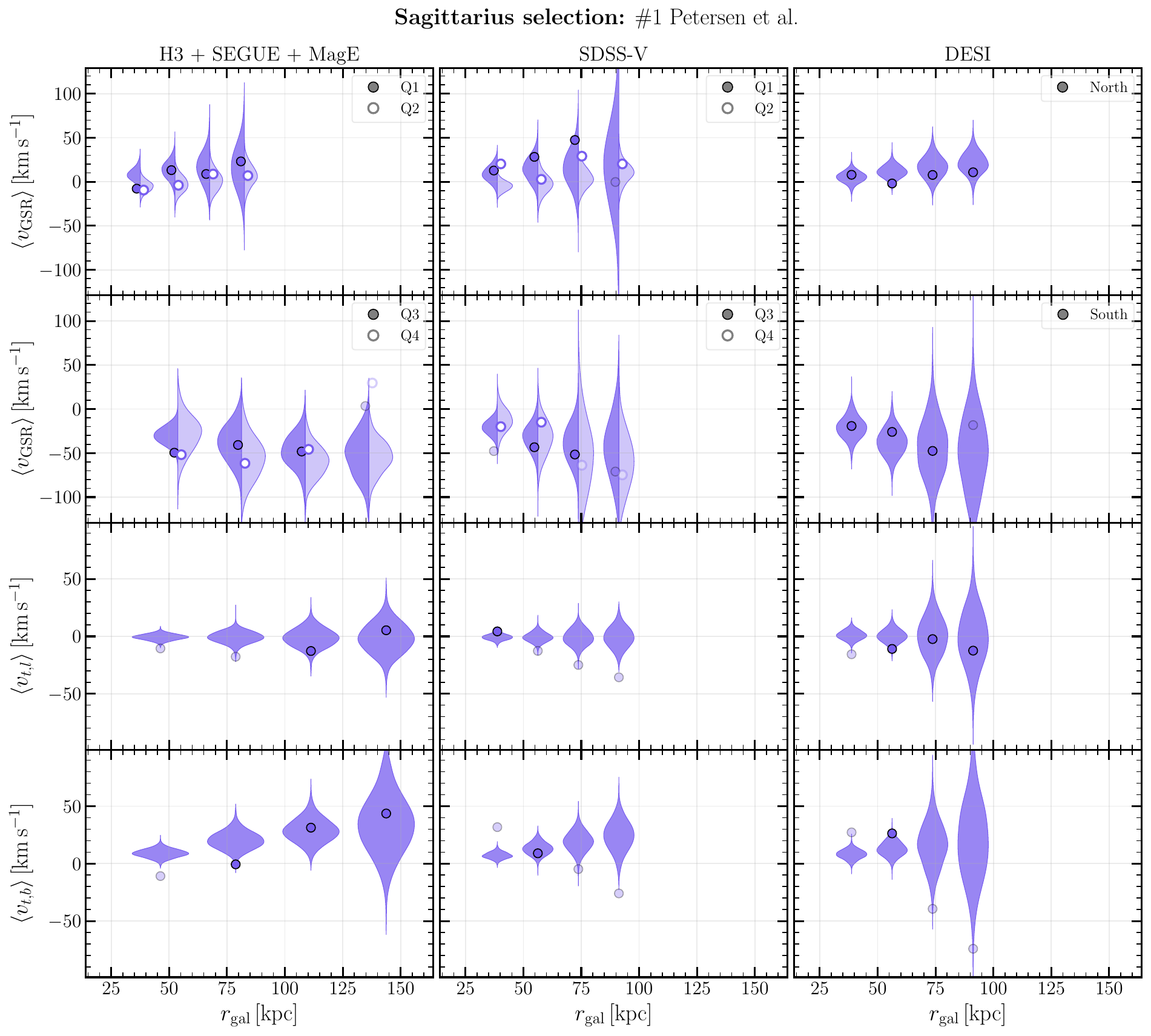}
    \caption{\textbf{Predictive Posterior Check -- Mean velocities:} Posterior predictive check for the posterior obtained with the \citet[][]{Petersen2021} Sagittarius selection. Violins show the distributions of the mean radial and tangential velocities generated from posterior samples.
    The observed data points are shown as the same colored markers.
    Data error bars are omitted as the generated data already include survey uncertainties. Transparent data points are those containing fewer than 5 stars or lying $\geq 2\sigma$ from the simulation suite mean.}
    \label{fig:B1}
\end{figure*}

\begin{figure*}
    \centering
    \includegraphics[width=\linewidth]{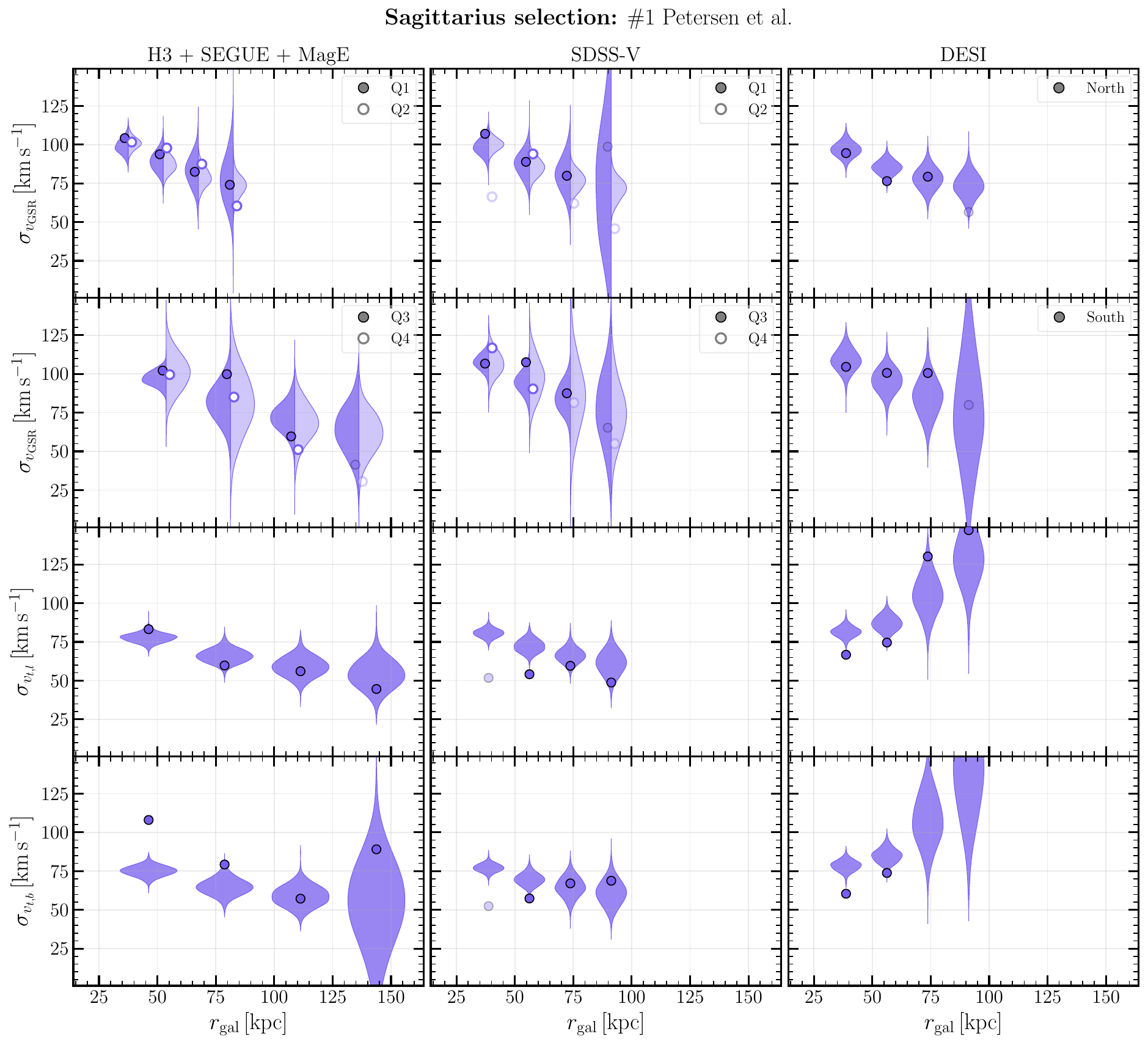}
    \caption{\textbf{Predictive Posterior Check -- Velocity dispersions:} Posterior predictive check for the posterior obtained with the \citet[][]{Petersen2021} Sagittarius selection. Violins show the distributions of the radial and tangential velocity dispersions as generated from posterior samples.
    The observed data points are shown as the same colored markers.
    Data error bars are omitted as the generated data already include survey uncertainties. Transparent data points are those containing fewer than 5 stars or lying $\geq 2\sigma$ from the simulation suite mean.}
    \label{fig:B2}
\end{figure*}

Fig.~\ref{fig:B1} and Fig.~\ref{fig:B2} show the PPC for the posterior obtained with the \citet{Petersen2021} Sagittarius selection (i.e. the purple contours in all figures).
The violins show the distributions of the mean and dispersion of the radial and tangential velocities, generated using parameters sampled from this posterior.
The observed values are shown as markers of the same color, and are the same points as in Fig.~\ref{fig:3} and Fig.~\ref{fig:4}.
Measurement errors are not shown because the generated data already incorporate survey uncertainties. The simulated data reproduce the observations well in most distance bins. However, a few data points are clearly difficult to reconcile with the simulations.
The origin of these discrepancies most likely falls somewhere between the simulations and the data.
Our low-fidelity rigid MW--LMC models capture global velocity perturbations but may miss smaller-scale ones, while the data may still contain unresolved substructures.
Future work combining MF-SBI with larger samples of distant stars may help to alleviate these tensions.

\subsection{Tests of Accuracy with Random Points}
Coverage tests provide a direct check on the accuracy of an estimated posterior, by testing whether its credible intervals contain the true parameter values at the expected rate. 
In one dimension, a credible interval can be defined as, for example, the narrowest interval enclosing 68\% of the posterior probability. 
We draw test parameters $\theta_{\rm test}$ from the prior $p(\theta)$, simulate the corresponding data $x_{\rm test}$, and infer the posterior $p(\theta \mid x_{\rm test})$. 
For a well-calibrated posterior, $\theta_{\rm test}$ should lie within the 68\% credible interval in 68\% of cases. 
Repeating this over many draws and across a range of credibility levels therefore tests whether the posteriors are reliable.

\begin{figure}
    \centering
    \includegraphics[width=0.8\linewidth]{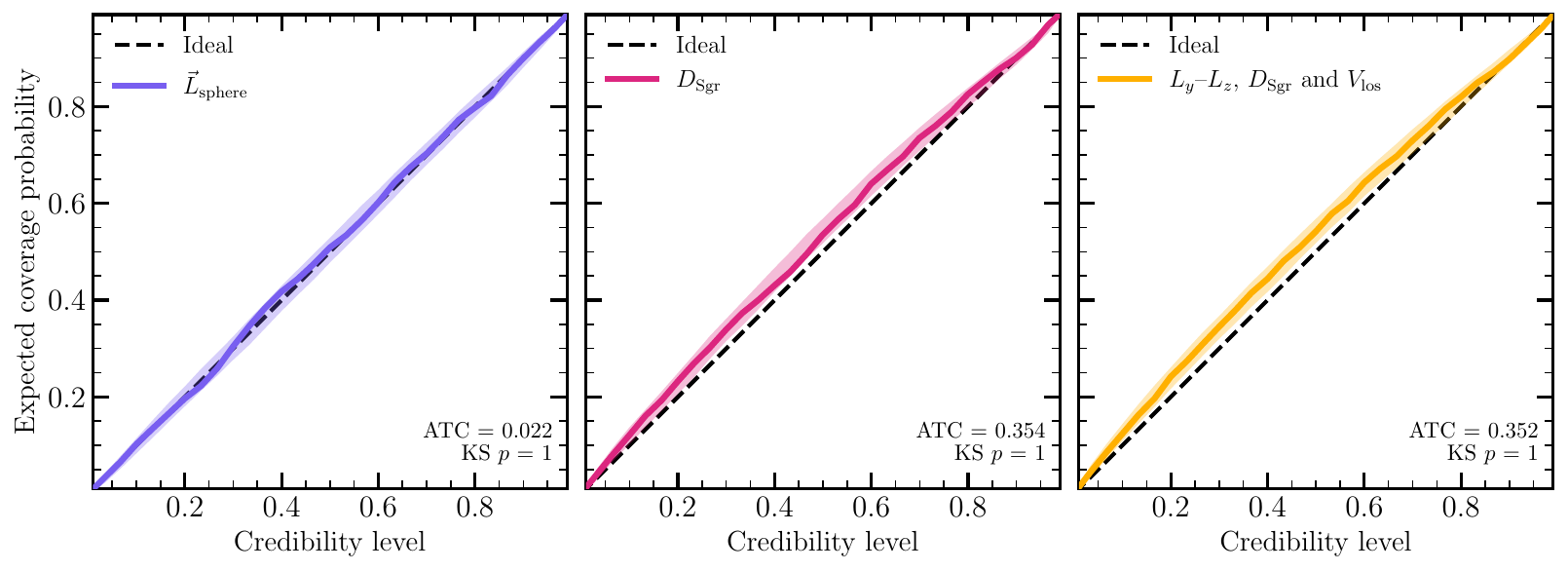}
    \caption{\textbf{Coverage probability posterior check:} For the posteriors conditioned on the datasets with the various Sagittarius selections \citep[left panel,][]{Petersen2021}, \citep[middle panel,][]{Bystrom2025} and \citep[right panel,][]{Chandra2025a} we show the probability of finding true test parameters in the appropriate credible intervals matches the expected coverage probability. A bootstrapped $1\sigma$ uncertainty is shown as the shaded region.}
    \label{fig:B3}
\end{figure}

We perform a coverage probability check using the ‘Tests of Accuracy with Random Points' method \citep[TARP,][see their figs.~1\&2 for further intuition]{Lemos2023} as implemented in the \texttt{sbi} Python package \citep{tejero-cantero2020sbi}.
This test is straightforward for our SBI framework as we have many pre-existing simulations with an amortised inference scheme, i.e., each data evaluation is computationally cheap without the need to retrain the neural network \citep{Mittal2025}.
Using a test set of $1000$ simulations that were not used to train the network, we show the TARP coverage probabilities for each posterior in Fig.~\ref{fig:B3}.
To show the expected coverage matches the credibility level we measure the Area To Curve (ATC) i.e., the area between the ideal and estimated TARP curves for credibility levels above 0.5. 
If ${\rm ATC} \gg 0$ this indicates an overly wide posterior (i.e., under-confident) while ${\rm ATC} \ll 0$ indicates an overly narrow (i.e., over-confident) one. 
Additionally, we employ a Kolmogorov--Smirnov (KS) test to compare the estimated TARP curve with the ideal curve. 
A $p$-value below 0.05 rejects the null hypothesis that the two curves are identical.
For the posterior trained following the \citet[][left panel]{Petersen2021} Sagittarius selection, we find the expected coverages match the credibility interval, with ATC values $\lesssim 0.03$ and a KS p-value of $1.0$. 
In contrast, the posterior trained with theand \citet[][middle panel]{Bystrom2025} and \citet[][right panel]{Chandra2025a} selections are slightly under-confident \citep[see fig.~2 of][]{Lemos2023}, as reflected by an ATC value of $\sim$0.35. 
However, the KS $p$-value of 1.0 indicates that the two curves are statistically consistent, so we do not reject the expected posterior coverage. 
Crucially, an under-confident posterior does not imply a biased one, only that the posterior widths are broader than expected. 
One implication is that our adopted intrinsic and summary statistic uncertainties are conservative, so the true parameter precision is better than reported. 
The accuracy of the trained posterior can instead be assessed by comparing the true and predicted parameter values of the test simulations; see Sec.~\ref{appB3}.

\subsection{True vs.~predicted model parameters}\label{appB3}

We use a train--test split to assess whether the posterior is accurate across the full parameter ranges. Specifically, we reserve 1000 of our rigid simulations as a test set, which is not used to train the neural posterior estimator. For each test simulation, we pass its simulated data, including all uncertainties, through the trained posteriors of Sec.~\ref{sec:results} to predict the model parameters ($M_{200,\,\rm MW}$, $M_{\rm LMC}$, $v_{\rm travel}$, $l_{\rm apex}$ and $b_{\rm apex}$).
For posteriors and model parameters, we find that their true and predicted values agree within $1\sigma$ uncertainty across most of the full prior ranges; see table~1 in \citet{Brooks2026c}.
The exceptions occur for the extreme values in the prior range e.g., very large LMC masses ($M_{\rm  LMC} \gtrsim 35\times 10^{10} \, \rm M_{\odot}$) or $l_{\rm apex}$ values around $\pm 180^{\circ}$.
This is not a concern as these regions of parameter space are very unlikely to contain the true values.

\section{Parameter inference with Gaia DR3 or Gaia DR4 proper motions}\label{appC}

The improved precision in the measured proper motion velocities is one of the significant differences between Gaia DR3 and DR4. 
Even for a single spectroscopic dataset, without combining surveys as in this work or making any other modelling improvements, the improved proper motion uncertainties from Gaia DR4 alone may improve constraints on the MW--LMC model parameters.

In \citet{Brooks2026c}, we used an outer halo H3 + SEGUE + MagE catalog of $\sim 1500$ stars, cross-matched with Gaia DR3 proper motions. 
To test the impact of improved proper motions, we replace these with Gaia DR4 values for the same catalog. 
Applying the same SBI framework as \citet{Brooks2026c} lets us directly compare the MW--LMC constraints obtained with DR3 and DR4 proper motions and their uncertainties, and so quantify the additional constraining power from the improved proper motion precision alone.
We find that the DR4 proper motions alone produce a negligible change in the precision of the inferred model parameters. 
This is somewhat expected, as the uncertainties on the distance-binned velocity summary statistics are dominated by the intrinsic velocity dispersion of the halo and the number of stars per bin, and not by proper motion errors until much greater Galactocentric distances.
Improved DR4 proper motions will be most beneficial when used in combination with larger datasets with more outer halo stars that reach the most distant parts of our Galaxy.
This further motivates our approach in this study to combine outer halo stars from multiple spectroscopic surveys, as well as motivates future surveys to specifically target more stars at large Galactocentric distances.

\bibliography{biblio}{}
\bibliographystyle{aasjournalv7}

\end{document}